\documentclass{article}
\usepackage{arxiv}

\usepackage[T1]{fontenc}
\usepackage{microtype}
\usepackage{amsmath,amssymb,amsthm,mathtools}
\usepackage{enumitem,booktabs,longtable,array}
\usepackage[colorlinks,linkcolor=blue!55!black,urlcolor=blue!55!black]{hyperref}
\usepackage{xcolor}
\usepackage{tikz}
\usetikzlibrary{arrows.meta}
\usepackage[nameinlink,capitalize]{cleveref}

\newtheorem{theorem}{Theorem}[section]
\newtheorem{corollary}[theorem]{Corollary}

\newtheorem{lemma}[theorem]{Lemma}
\theoremstyle{definition}
\newtheorem{definition}[theorem]{Definition}
\newtheorem{example}{Example}
\newtheorem*{definition*}{Definition}
\setlist{nosep}

\usepackage[title]{appendix}

\newcommand{\VG}{V_{\mathrm G}}
\newcommand{\VS}{V_{\mathrm S}}
\newcommand{\Vm}{V_{\mathrm{merge}}}
\newcommand{\Vc}{V_{\mathrm{copy}}}
\newcommand{\cut}{\lambda}
\newcommand{\Dvec}{\mathbf D}
\newcommand{\Topt}[1]{T^\star_{\mathrm{#1}}}
\newcommand{\Tlat}[1]{T_{\mathrm{#1}}(\alpha)}
\newcommand{\Tmin}{T^{\min}_{\mathrm{AGv}}}
\newcommand{\vm}{v^{\mathrm{merge}}}
\newcommand{\vc}{v^{\mathrm{copy}}}

\newcommand{\eg}{\emph{e.g.,}}

\title{A Theory of Collective Communications}
\author{Ryan Yang\\ \small\href{mailto:yry@mit.edu}{\texttt{yry@mit.edu}}}
\date{}

\begin{document}
\maketitle

\begin{abstract}
Collectives are core primitives for constructing distributed systems such as distributed machine learning systems. The importance of collectives has motivated a large number of studies, resulting in advances in both effective scheduling algorithms such as ring-based algorithms and high-performance implementation frameworks such as NCCL. In particular, the recent forests-based approaches apply graph-theory advances such as tree packing to establish optimal collective bandwidth for AllGather, making advances to handle increasingly larger and more heterogeneous network topologies. 

Motivated by this promising direction, we derive and prove maximal bandwidth characterization for the AllGatherV, AllReduce, and Scan collectives, providing a complete set of results covering all commonly used collectives. In the theoretical foundations, we not only extend the previous AllGather bound to AllGatherV, but additionally establish, complete, realizable bandwidth-optimal bounds on AllReduce and Scan. In the design framework, we introduce merge-copy graphs on collective design to reach bandwidth optimality, and show that using only graph-theoretic spanning trees has systematic gaps. In algorithmic design, we construct substantially more efficient collective generation algorithms. For example, we reduce the complexity of bandwidth-optimal AllGather generation algorithms from the state-of-the-art $O(N^8)$ to $O(Nm^{1+o(1)})$, where $N$ and $m$ are the number of nodes and edges in the network; for $N$ = 256 GPUs, we show a practical runtime speedup of 2800x+. We also develop an $O(m^{3+o(1)})$ algorithm for AllReduce with forward-only switches, and an $O(m^{4+o(1)})$ algorithm for Scan.
\end{abstract}

\section{Introduction}
\label{sec:introduction}
Collectives such as AllReduce and AllGather are core primitives for building distributed systems. For example, the basic scaling technique for distributed training is data parallelism (DP), which depends on AllReduce to collect the gradients at different replicas; to handle increasingly large models, tensor parallelism (TP) and sequence parallelism (SP) are essential~\cite{shoeybi2019megatron,korthikanti2023reducing}, and they depend on AllGather; to handle increasingly larger attention state, newer models (\eg Kimi 3) adopt linear attention style structure, and they use Scan as the collective.

The importance of collectives has motivated a large number of projects,  to improve collective efficiency and handle increasingly larger system sizes and system heterogeneity, including both compute device (which we refer to as GPU) and switching device heterogeneity. In particular, existing projects fall into 3 categories: 1) vendor libraries, 2) schedule generators, and 3) forest generators. Although each category of work makes advances, each has remaining issues or incompleteness:
\begin{itemize}
    \item Vendor libraries (a list see Table 1 below) are robust and highly optimized, but choose from a small menu of fixed algorithms: mainly rings, one- and two-shot exchanges, double binary trees, recursive doubling and halving, and hierarchical compositions of these. The choice is typically made by heuristics or tuned cost models, with no guarantee of optimality on a given topology.

     \item Schedule generators search for a schedule on a given topology. SCCL (2021)~\cite{sccl} uses a satisfiability solver, while TACCL (2023)~\cite{taccl}, TE-CCL (2024)~\cite{teccl} and SyCCL (2025)~\cite{syccl} use mixed-integer programs, which are expressive but NP-hard in general. TACOS (2024)~\cite{tacos} instead matches chunks to links greedily, BFB (2025)~\cite{bfb} solves linear programs over synchronous steps, and OptCCL (2026)~\cite{optccl} relaxes a multicommodity-flow formulation to a linear program. A project in this approach is based on formal model and hence can compute optimal resolution, but because they tend to map to integer programming early, and hence face scalability challenges. 

    \item Forest generators emerge as a new approach that packs data along weighted spanning trees. Blink (2020)~\cite{blink} packs rooted spanning trees, and MultiTree (2021)~\cite{multitree} greedily grows one tree per GPU. ForestColl (2026)~\cite{forestcoll} computes throughput-optimal AllGather forests in polynomial time, 
    matching a cut bound, and reverses them for ReduceScatter. Running the two in sequence gives AllReduce, but not always optimally. DualColl (2026)~\cite{dualcoll} instead approximates the best AllReduce tree packing to any desired accuracy. A limitation of the existing work is that they do not give a closed form for the AllReduce optimum; neither do they optimize for switches that can multicast or reduce. ForestColl \cite{forestcoll} demonstrates such bounds narrowly on a subset of allowed communication, for operations Broadcast and AllGather. 
    \item General roofline analysis includes information-theoretic approaches that study the fundamental limits of collective communication. Zhou and Sun (2026)~\cite{zhou2026computationrateallreduce}consider AllReduce on arbitrary directed networks without switches, allowing general network coding. They establish lower and upper bounds that do not generally coincide, and do not model switches or various switch capabilities in the capacity graph, or different implementations of AllReduce other than reduce-broadcast per slice.
\end{itemize}


This paper is motivated by the previous projects, in particular, the promising forest generator direction. However, this paper goes beyond them to make contributions to try to build a complete theory of collective communications.

The starting point of this study is to conduct a systematic analysis of common collectives. \cref{tab:collectives} is the result, which lists the collectives provided by all common collective libraries. Although together they expose a large number of collectives, the collectives are not independent. For example, broadcast is a special case of AllGatherV, and reduce can be realized by a reverse broadcast. Since AllToAllV is multicommodity flow, which is already well studied, a complete theory of collective communications can be achieved by studying 3 collectives: AllGatherV, AllReduce, and Scan.

\begin{table}[htbp]
\centering
\small
\newcommand{\Y}{$\checkmark$}
\begin{tabular}{@{}>{\raggedright\arraybackslash}m{5.2cm}ccccccc@{}}
\toprule
Operation & MPI & NCCL & XLA HLO & HCCL & RCCL & oneCCL & FlagCX\\
\midrule
AllGather, \textbf{AllReduce}, AllToAll, Broadcast, Recv,
ReduceScatter, Send & \Y & \Y & \Y & \Y & \Y & \Y & \Y\\
\addlinespace
Reduce & \Y & \Y & & \Y & \Y & \Y & \Y\\
Scatter & \Y & \Y & & \Y & \Y & & \Y\\
Gather & \Y & \Y & & & \Y & & \Y\\
\textbf{AllToAllV} & \Y & & \Y & \Y & \Y & \Y & \Y\\
\textbf{AllGatherV} & \Y & & & \Y & & \Y & \\
ReduceScatterV & \Y & & & \Y & & & \\
GatherV, \textbf{Scan}, ScatterV & \Y & & & & & & \\
CollectivePermute & & & \Y & & & & \\
\bottomrule
\end{tabular}
\caption{Collectives offered by existing libraries. The four primitives, shown in bold, cover all 17. This is because AllGatherV has (AllGather, Broadcast, ReduceScatter, Reduce, ReduceScatterV) special/reversal cases. AllToAllV has (Scatter, ScatterV, Gather, GatherV, AllToAll and Permute) as special cases.}
\label{tab:collectives}
\end{table}

Identifying AllGatherV, AllReduce, and Scan as the core collectives, we go on to derive and prove maximal bandwidth characterization and constructions for all of them, providing the first complete set of achievable upper bound results covering all commonly used collectives. Deriving these complete results, however, is non-trivial and we need to address a set of issues and challenges.
\begin{itemize}
\item First, in the design framework, we identify that using only graph-theoretic spanning trees, as in previous work, has systematic optimality gaps; hence, we address the issue by introducing merge-copy graphs (MCGs), a more general collective distribution structure on collective design, to reach bandwidth optimality.

\item Second, although MCGs provide a complete build block, constructing bandwidth-optimal MCGs for AllReduce and Scan remain open. We separate the concepts of a logical dataflow MCG, from the placement of the MCG, and develop lemmas for proving what subsets of MCGs are sufficient.

\item Third, even if one can have a basic construction algorithm, it is important that the construction is efficient, to handle increasingly larger and heterogeneous network. In this aspect, we construct substantially more efficient collective generation algorithms. In particular, we reduce the complexity of bandwidth-optimal AllGather generation algorithms from the state-of-the-art $O(N^8)$ to $O(Nm^{1+o(1)})$, where $N$ and $m$ are the number of nodes and edges in the network; for $N$ = 256 GPUs, we show a speedup from more than 6 minutes to 0.134 seconds, as well as an $O(m^{3+o(1)})$ algorithm for AllReduce and $O(m^{4+o(1)})$ algorithm for Scan.
\end{itemize}

The rest of the paper is organized as follows. In Section 2, we introduce the network models and notations. In the next 3 sections, we present the results for AllGatherV (Section 3), AllReduce (Section 4), Scan (Section 5), respectively, covering all core collectives. In Section 6, we go even further and provide results on general collectives. We conclude and give next steps in Section 7. Detailed proofs are in the Appendix.

\section{Network, Distribution Structures, Metrics}
\label{sec:model}

We start by introducing the models and notations. For a complete list of notations, please see \cref{tab:notation}. 

\subsection{Networks}
We model the network as a graph $G=(V,E,c)$, where $V$ is the set of nodes, $E$ the set of directed edges, and $c$ the edge capacities.

\begin{definition}[Network Nodes]
We consider both GPUs and switches; therefore, let $V=\VG\sqcup\VS$, where $\VG$ is the set of GPUs, and $\VS$ the set of switches. Let $n=|V|$ be the total number of GPUs and switches. Each node in $V$ can forward. We consider a general network where each individual switch may or may not have multicast capability and independently may or may not have in-switch-reduction capabilities; therefore, let the set $\Vc$ be the set of nodes that can perform copy (multicast) and $V_{merge}\subseteq V$ the set of nodes that can do computation. We assume that each GPU can perform multicast (copy) and computation (merge); therefore, $\VG \subseteq \Vc \subseteq V$ and $\VG \subseteq V_{merge} \subseteq V$. 
\end{definition}

\begin{definition}[Edges and Capacities]
Let $m=|E|$ be the total number of links, where each link $e=(u,v)\in E$ has capacity $c_e=c_{uv}>0$. Define the total egress capacity of a node $u$ to be the sum of capacities of all links from $u$ to other nodes; formally $c^+(u)=c^+(\{u\}) := \sum_{v: (u,v)\in E} c_{uv}$, and the total ingress capacity to be $c^-(u) := \sum_{v: (v,u)\in E} c_{vu}$. More generally, define the total egress capacity of a set $X\subset V$ to be the total capacity of edges from $X$ to a vertex outside of $X$, formally $c^+(X)=\sum_{(u,v)\in E: u\in X, v\notin X} c(u,v)$, and ingress capacity $c^-(X) = \sum_{(u,v)\in E: u\notin X, v\in X} c(u,v)$.
\end{definition}

\begin{definition}[Symmetric-Duplex and Eulerian Networks]
In this paper, we focus on \emph{symmetric-duplex} networks, as our survey shows that all real-life networks are such: a network $G$ is \emph{symmetric-duplex} if and only if $c_{uv}=c_{vu}$ for all $u,v$. A super set of symmetric-duplex networks is Eulerian networks: a network $G$ is \emph{Eulerian} if each node has equal ingress and egress capacity; formally $c^+(v)=c^-(v)$ for all $v\in V$.

\end{definition}
\begin{example}\label{ex:capnet}
The figure below is an example symmetric-duplex network, with GPUs $v_0,v_1,v_2,v_3$, the gray switches $a,b,e,f$ are in $\Vm$ but not in $\Vc$, the white switches $c,d,x,y,z$ are in $\Vc$ but
not in $\Vm$, and each edge's label represents capacity in each direction.
\begin{center}
\begin{tikzpicture}[semithick,font=\small,
 gpu/.style={circle,draw,minimum size=7mm,inner sep=0pt},
 mer/.style={rectangle,draw,fill=black!15,minimum size=6mm,inner sep=1pt},
 cop/.style={rectangle,draw,minimum size=6mm,inner sep=1pt},
 lab/.style={fill=white,inner sep=1pt,font=\scriptsize}]
\node[gpu] (v0) at (0,3) {$v_0$};   \node[gpu] (v1) at (1,1.5) {$v_1$};
\node[mer] (a) at (2.2,3) {$a$};    \node[cop] (x) at (2.2,1.5) {$x$};
\node[cop] (c) at (4,3) {$c$};      \node[mer] (e) at (4,1.5) {$e$};
\node[cop] (d) at (6,3) {$d$};      \node[mer] (f) at (6,1.5) {$f$};
\node[mer] (b) at (7.8,3) {$b$};    \node[cop] (y) at (7.8,1.5) {$y$};
\node[gpu] (v2) at (10,3) {$v_2$};  \node[gpu] (v3) at (9,1.5) {$v_3$};
\node[cop] (z) at (5,0) {$z$};
\foreach \p/\q in {v0/a,v1/a,a/x,a/c,d/b,b/y,b/v2,b/v3} \draw (\p)--node[lab]{$5$}(\q);
\foreach \p/\q in {c/e,d/f,x/e,f/y} \draw (\p)--node[lab]{$2$}(\q);
\draw (c)--node[lab,pos=.27]{$2$}(f);
\draw (d)--node[lab,pos=.27]{$2$}(e);
\foreach \p in {e,f} \draw (\p)--node[lab]{$4$}(z);
\draw[rounded corners=6pt] (v1)|-node[lab,pos=.75]{$3$}(z.170);
\draw[rounded corners=6pt] (v3)|-node[lab,pos=.75]{$3$}(z.10);
\draw[rounded corners=6pt] (v0)|-node[lab,pos=.75]{$3$}(z.200);
\draw[rounded corners=6pt] (v2)|-node[lab,pos=.75]{$3$}(z.340);
\end{tikzpicture}
\end{center}
\end{example}

\medskip 
\subsection{Basic Distribution Structures}
An efficient implementation of a collective constructs distribution structures on a given network. There are two fundamental distribution structures: 1) spanning out-trees and spanning in-trees, and 2) Merge-Copy Graphs (MCGs). Both existing collective algorithms and the optimal constructions in this paper can be composed using these structures, defined below.

\begin{definition}[Spanning Out-Trees and Spanning In-Trees]
As we will see, a basic structure is to broadcast from a GPU $r\in \VG$ through the network to a set $U\subseteq V$ that includes all GPUs as well as some intermediate switches; that is $\VG\subseteq U\subseteq V$. Denote such a broadcast as a spanning out-tree $T\colon r \to U$, which is a directed tree for which for every $v\in U$, there is a unique path from $r$ to $v$.

Another basic structure is to compute the merge of values from a set of nodes $\VG\subseteq U \subseteq V$, ending on GPU $r\in \VG$. Denote such a merge as a spanning in-tree $T\colon U\to r$, which is a directed tree where for every $v\in U$ there is a unique path from $v$ to $r$.
\end{definition}

We will demonstrate in \cref{sec:agv} that optimal AllGather is equivalent to packing just a set of spanning out-trees, with each rooted at a GPU in $\VG$, and with the same total weight of trees rooted at each node in $\VG$. Optimizing AllReduce, however, reveals that spanning out-trees and in-trees do not allow generic computation. Next, we define Merge-Copy Graphs, which are essentially dataflow graph, to capture generic distribution structure.

\begin{definition}[Merge--copy graph]
A \emph{merge--copy graph} (MCG) is a directed acyclic graph (DAG) with leaves pinned to GPUs. It has a set of nodes representing input data at GPU, intermediate operations, and output at GPU. Specifically, an input node represents a GPU's starting data, an output node represents the target output of a collective at a GPU, and an intermediate operation node combines its inputs by $\oplus$ and sends the resulting value along every outgoing edge. Local inputs are allowed.

Note, an MCG ends with each output GPU expression holding
\[\bigoplus_i\text{(number of paths in the MCG from input $i$ to output GPU)} \times \text{(input i)}.\]
Consequently, an MCG correctly computes a collective if and only if the path counts correspond to the pre/postconditions of the collective.

A placement of an MCG assigns each node in the MCG to a GPU or switch. Each input or output node must be placed on its specified GPU, and each intermediate node can be placed on either a GPU or a Switch, conditional on, all intermediate nodes with indeg$\geq 2$ must be in $V_{merge}$, and all nodes with outdeg$\geq 2$ must be in $\Vc$. One can see that spanning out-trees and in-trees are instances of placed MCGs.
\end{definition}

\begin{example}[An MCG and its placement]\label{ex:mcg}
An example MCG is shown below. It computes AllReduce for the four $x_i$ inputs; that is, output $y_j=\bigoplus_{i=0}^3 x_i$ for every $j$. Nodes marked $\oplus$ merge and
nodes marked $\bullet$ copy. On the right is its placement on the network of
\cref{ex:capnet}.
\begin{center}
\begin{tikzpicture}[>=Stealth,semithick,font=\small,
 gpu/.style={circle,draw,minimum size=6.5mm,inner sep=0pt},
 mer/.style={rectangle,draw,fill=black!15,minimum size=5.5mm,inner sep=1pt},
 cop/.style={rectangle,draw,minimum size=5.5mm,inner sep=1pt}]
\foreach \s/\inn/\out/\A/\B/\C/\D/\E/\F/\X/\Y/\name in {
  0/x/y/\oplus/\oplus/\bullet/\bullet/\oplus/\oplus/\bullet/\bullet/MCG,
  8.2/v/v/a/b/c/d/e/f/x/y/Placed MCG}{
 \begin{scope}[shift={(\s,0)}]
 \foreach \i/\h in {0/2.4,1/1.6,2/.8,3/0}{
  \node[gpu] (i\i) at (0,\h) {$\inn_\i$}; \node[gpu] (o\i) at (7,\h) {$\out_\i$};}
 \node[mer] (a) at (1.4,2) {$\A$};  \node[mer] (b) at (1.4,.4) {$\B$};
 \node[cop] (c) at (2.7,2) {$\C$};  \node[cop] (d) at (2.7,.4) {$\D$};
 \node[mer] (e) at (4.3,2) {$\E$};  \node[mer] (f) at (4.3,.4) {$\F$};
 \node[cop] (x) at (5.6,2) {$\X$};  \node[cop] (y) at (5.6,.4) {$\Y$};
 \foreach \p/\q in {i0/a,i1/a,i2/b,i3/b,a/c,b/d,c/e,c/f,d/e,d/f,e/x,f/y,x/o0,x/o1,y/o2,y/o3} \draw[->] (\p)--(\q);
 \node at (3.5,-.8) {\name};
 \end{scope}}
\end{tikzpicture}
\end{center}
\end{example}

\subsection{Performance Metrics}
We investigate both latency and bandwidth of a collective, with focus on bandwidth in this paper. 

\begin{definition}[Delay model]
The transmission of a piece of data on edge $e=(u,v)$ includes both transmission delay and propagation delay. Similar to Internet QoS architecture, we start with a fluid model: given a link with capacity $c_e$, during a small interval $dt$, a collective can send at most $c_e\,dt$ bytes into the link $e$ in time interval $[t,t+dt]$, and the bytes will arrive at time $t+dt+\alpha_e$, where $\alpha_e\ge0$ represents the propagation and start up delay. For a collective $\mathrm{op}$, $\Tlat{op}$ is the optimal time in this delay model. To focus on bandwidth, we set $\alpha=0$, and the \emph{bandwidth time} $\Topt{op}=T_{\mathrm{op}}(0)$ is the optimal time in this bandwidth focused model. The reverse of the optimal bandwidth time, is defined as the optimal bandwidth, which is the data size divided by the bandwidth size, when the data size goes to infinity.
\end{definition}

Applying the metric definition to the preceding located MCG example, one can verify that in \cref{ex:capnet}, using only spanning out-trees and in-trees (reduce-then-broadcast) can achieve optimal bandwidth at most $8-\frac2{27}$. Whereas allowing for general MCGs, including \cref{ex:mcg}, can achieve optimal bandwidth of $8$. Hence, it is an example demonstrating the benefit of more general MCG.

Unless otherwise stated, we consider schedules consisting of placed MCGs operating on non-interacting slices. We separately investigate cross-slice coding in Appendix~B.
\newcommand{\grp}[1]{\addlinespace[4pt]\multicolumn{2}{@{}l}{\bfseries #1}\\*\addlinespace[1pt]}
\begin{longtable}
{@{}>{\raggedright\arraybackslash}p{.26\linewidth}>{\raggedright\arraybackslash}p{.70\linewidth}@{}}
\caption{Notation.}
\label{tab:notation}\\
\toprule
Symbol & Meaning\\
\midrule
\endfirsthead 
\toprule
Symbol & Meaning\\
\midrule
\endhead 
\bottomrule
\endfoot
\grp{Network}
$G=(V,E,c)$ & Directed network\\
$\VG,\ \VS$ & GPUs and switches, with $V=\VG\sqcup\VS$\\
$N,\ n,\ m$ & $|\VG|$, $|V|$ and $|E|$\\
$e=(u,v)$ & Link from $u$ to $v$\\
$c_e,\ c_{uv}$ & Capacity of link $e=(u,v)$\\
$\Vm,\ \Vc$ & Nodes that can merge and nodes that can copy, each containing $\VG$\\
\grp{Cuts}
$X$, $A$ & Subset of $V$, $\VG$ respectively\\
$c^+(X),\ c^-(X)$ & Total capacity leaving and entering $X$\\
$\cut(A)$ & Minimum of $c^+(X)$ over $X$ with $X\cap\VG=A$\\
$\Pi$ & Partition of $\VG$ into at least two parts\\
$\mathcal Q$ & Family of at least two disjoint nonempty subsets of $\VG$\\
$s_{\max}$ & Largest size of a receiving side of a tight cut for AllGather\\
\grp{Data and collectives}
$x_i,\ y_j$,\ $I_j$ & Input, output, Inputs summed in $y_j$\\
$\oplus$ & Reduction operator\\
$D_v,\ \Dvec$ & Shard size at GPU $v$, and the vector of shard sizes\\
$D(X)$ & Total shard size in $X$\\
$D$ & Total shard size $D(V)$ for AllGather and AllGatherV; size of each GPU's input for the reductions and Scan\\
$D_k$ & Size of block $k$ per input\\
$V_{\mathrm{hold}}(k),\ V_{\mathrm{recv}}(k)$ & Initial holders and required receivers of block $k$\\
$g_j$ & GPU of rank $j$ in Scan\\
\grp{Time}
$\alpha_e$ & Link $e$ fixed delay\\
$\Tlat{op}$ & Optimal time of a collective in the fluid model with delay $\alpha$\\
$\Topt{op}$ & Bandwidth time, $T_{\mathrm{op}}(0)$\\
AG, AGv, B, RS, RSv, R, AR & AllGather, AllGatherV, Broadcast, ReduceScatter, ReduceScatterV, Reduce, AllReduce as value of op\\
$\Tmin$ & Minimum of $\Topt{AGv}(\Dvec)$ over $\Dvec\ge0$ with $D(V)=D$\\
$\Topt{root}$ & Bandwidth time of AllReduce with rooted MCGs\\
\grp{Schedules and packings}
$\sigma,\ \Sigma_k$ & Placed MCG, and the set of placed MCGs that compute block $k$\\
$a_e(\sigma)$ & Number of traversals of link $e$ by $\sigma$\\
$z_{k,\sigma}$ & Bytes of block $k$ sent with placed MCG $\sigma$\\
$\ell_e$ & Price of link $e$\\
$\mathrm{cost}_k(\ell)$ & Minimum cost of a placed MCG for block $k$ under prices $\ell$\\
$U$ & Set with $\VG\subseteq U\subseteq V$ in which trees may branch\\
$\Phi$ & Maximum packing rate of routed spanning trees branching only at GPUs\\
$\vm_j,\ \vc_j$ & Merge and copy nodes of rank $j$ in the serial MCG\\
$w$ & Treewidth bound\\
$h$ & Largest depth of an out-tree in a schedule\\
$\Delta$ & Largest diameter of a tree in a packing\\
\grp{Boxes}
$B$ & Number of boxes\\
$s_j,\ s$ & GPUs in box $j$, and their common value\\
$r_j,\ r$ & Network bandwidth of each GPU in box $j$, and its common value\\
$d_j,\ d$ & Capacity of each in-box link in box $j$, and its common value\\
\end{longtable}

\section{AllGatherV}\label{sec:agv}
We start with the results for AllGatherV, which has as special cases both Broadcast and AllGather. Work on AllGatherV therefore directly translates to AllGather and is a strict superset. The AllGatherV option begins with each GPU $v\in \VG$ holding $D_v\ge0$ bytes, and the postcondition is that each GPU holds all data. Denote the overall payload with $\Dvec=(D_v)_{v\in\VG}$, and define the amount of unique data initially held in a subset $X\subseteq V$ to be $D(X)=\sum_{v\in X\cap\VG}D_v$.

\begin{theorem}[Optimal time]\label{thm:agv}
Let $G$ be Eulerian. Regardless of switch capabilities $\Vm$ and $\Vc$, the minimal finishing time is
\[
\Topt{AGv}(\Dvec)=\max_{\substack{X\subseteq V\\0<|X\cap\VG|<N}}\frac{D(X)}{c^+(X)},
\]
and can be attained by MCGs that are spanning out-trees on $\VG$, using only forwarding capabilities of all switches.
\end{theorem}

\begin{theorem}[Algorithm] \label{thm:agalg}
Under the assumption that $|\VS|=O(|\VG|)$, and that capacities and shard sizes are integers of bounded size $N^{O(1)}$, as well as the
assumptions of \cref{thm:agv}, then:
\begin{enumerate}[label=(\alph*)]
\item $\Topt{AGv}(\Dvec)$ is computable in $m^{1+o(1)}$ expected time;
\item an optimal schedule, given as $O(\min\{m,N^2\})$ weighted spanning out-trees on $\VG$ without their
routes through switches, is computable in $O(N\,m^{1+o(1)})$ expected time.
\end{enumerate}
\end{theorem}

\begin{corollary}[Special cases and reversals]\label{cor:agv}
Under the assumptions of \cref{thm:agv}, with maxima over the same cuts $X$, the bandwidth times are as follows.
\begin{center}
\renewcommand{\arraystretch}{1.9}
\begin{tabular}{@{}lll@{}}
\toprule
Collective & Data & Bandwidth time\\
\midrule
AllGather & AllGatherV with $D_v=D/N$ &
$\displaystyle\Topt{AG}=\frac DN\max_X\frac{|X\cap\VG|}{c^+(X)}$\\
Broadcast from $u$ & AllGatherV with $D_u=D$ &
$\displaystyle\Topt{B}=D\max_{X\ni u}\frac{1}{c^+(X)}$\\
\midrule
ReduceScatterV & GPU $v$ requires $D_v$ bytes of the sum &
$\displaystyle\Topt{RSv}(\Dvec)=\max_X\frac{D(X)}{c^-(X)}$\\
ReduceScatter & ReduceScatterV with $D_v=D/N$ &
$\displaystyle\Topt{RS}=\frac DN\max_X\frac{|X\cap\VG|}{c^-(X)}$\\
Reduce to $u$ & ReduceScatterV with $D_u=D$ &
$\displaystyle\Topt{R}=D\max_{X\ni u}\frac{1}{c^-(X)}$\\
\bottomrule
\end{tabular}
\end{center}
The last three are attained by reversing AllGatherV MCGs constructed on $G'=(V,E',c')$, the transpose of $G=(V,E,c)$, where $c'(u,v)=c(v,u)$; reversing spanning out-trees gives spanning in-trees on $\VG$. In general, if $G$ is Eulerian, then $\Topt{RSv}(\Dvec)=\Topt{AGv}(\Dvec)$, $\Topt{RS}=\Topt{AG}$ and $\Topt{R}=\Topt{B}$.
\end{corollary}
\subsection{Empirical Runtime Performance}
We compare the time to generate optimal AllGather schedules on the NVIDIA
DGX A100 topologies used by ForestColl~\cite{forestcoll}. There are
$B=1,2,4,\ldots,128$ boxes of $8$ GPUs each. Each GPU is linked to the
NVSwitch of its box with capacity $300$ GB/s. For $B\ge2$, there are
additionally two InfiniBand switches shared across all boxes. GPU
$i=0,\ldots,7$ of each box is linked through its own NIC to InfiniBand
switch $i\bmod 2$, with capacity $25$ GB/s on both links. All links are
symmetric-duplex.

We report AllGather schedule generation times in seconds. The first
column of timings is taken from ForestColl~\cite{forestcoll}, which
uses a 128-core 2.2\,GHz CPU. We benchmark both the publicly available
Java implementation of ForestColl and our implementation of
\cref{thm:agalg} on a single Arm Cortex-X925 core. Given the increasing runtime trend, we did not complete measurement for $N=512,1024$ of ForestColl on our hardware.
\begin{center}
\renewcommand{\arraystretch}{1.2}
\begin{tabular}{@{}rrrr@{}}
\toprule
$N$ & ForestColl (paper) & ForestColl (Java, GitHub) & \cref{thm:agalg}\\
\midrule
   8 & --              &   0.16 & 0.000942 \\
  16 & $\approx 0.101$ &   0.63 & 0.00203  \\
  32 & $\approx 0.283$ &   1.44 & 0.00305  \\
  64 & $\approx 1.08$  &   5.77 & 0.00875  \\
 128 & $\approx 7.13$  &  44.45 & 0.0303   \\
 256 & $\approx 32.3$  & 384.36 & 0.134    \\
 512 & $\approx 250$   &     -- & 0.523    \\
1024 & $2{,}190$       &     -- & 2.75     \\
\bottomrule
\end{tabular}
\end{center}

\section{AllReduce}\label{sec:ar}

Every GPU holds $D$ bytes and requires the sum. $G$ is symmetric-duplex. A switch is \emph{forward-only},
\emph{copy-only}, \emph{merge-only} or \emph{full} if it is in neither $\Vm$ nor $\Vc$, only in $\Vc$, only in $\Vm$, or
in both. \emph{Reduce-then-broadcast} means that in each MCG some node lies on every path from an input to an output, so that it
reduces to that node and then broadcasts from it. We focus on reductions which are sums over a free commutative semigroup.

\begin{theorem}[When reduce-then-broadcast is optimal]\label{thm:cases}
The table covers the $8$ possible sets of copy-only, merge-only and full switches in a network. The answer is the same
with or without forward-only switches. \emph{Always} means that reduce-then-broadcast attains $\Topt{AR}$ on every network
with exactly these types. \emph{Not always} means that on some such network it does not.
\begin{center}
\begin{tabular}{@{}l@{\quad}cccc@{\qquad}cccc@{}}
\toprule
Copy-only & -- & $\checkmark$ & -- & -- & $\checkmark$ & $\checkmark$ & -- & $\checkmark$\\
Merge-only & -- & -- & $\checkmark$ & -- & $\checkmark$ & -- & $\checkmark$ & $\checkmark$\\
Full & -- & -- & -- & $\checkmark$ & -- & $\checkmark$ & $\checkmark$ & $\checkmark$\\
\midrule
Reduce-then-broadcast optimal & \multicolumn{4}{c@{\qquad}}{Always} & \multicolumn{4}{c}{Not always}\\
\bottomrule
\end{tabular}
\end{center}
Let $\Topt{root}$ be the optimal bandwidth time using only reduce-then-broadcast. Over all networks,
\[
\frac{36}{35}\ \le\ \sup_G\frac{\Topt{root}}{\Topt{AR}}\ \le\ \frac76 .
\]
\end{theorem}

We now analyze cases where it is demonstrated that reduce-then-broadcast is sufficient.

\begin{theorem}[No full switches]\label{thm:ar}
Suppose that one of the following holds: 1) there are only forward-only and merge-only switches, 2) only forward-only and copy-only switches, 3) only forward-only, merge-only, and copy-only switches, and all merge-only and copy-only switches are adjacent only to GPUs. Then
\[
\Topt{AR}=\frac D\Phi,\qquad\text{where}\quad
\Phi=\min_{\substack{\Pi\text{ partition of }\VG\\|\Pi|\ge2}}\frac{\sum_{A\in\Pi}\cut(A)}{2(|\Pi|-1)}
\quad\text{and}\quad
\cut(A)=\min_{\substack{X\subseteq V\\X\cap\VG=A}}c^+(X).
\]
It is attained by reducing along spanning trees on $\VG$ and broadcasting back along the same trees, with switches only
forwarding. If capacities are integers of size $N^{O(1)}$, then
\begin{enumerate}[label=(\alph*)]
\item $\Topt{AR}$ is computable in $N\,m^{1+o(1)}$ time;
\item an optimal schedule, given as $m^{1+o(1)}$ weighted spanning trees with explicit routes, is computable in
$m^{3+o(1)}$ expected real arithmetic operations.
\end{enumerate}
\end{theorem}

\begin{theorem}[Full switches]\label{thm:full}
Suppose that all merge-only and copy-only switches are adjacent only to GPUs. Then $\Topt{AR}$ is the least $T$ for which
there are weighted trees such that
\begin{itemize}
\item each tree connects all GPUs and branches only at GPUs and full switches, and its edges are routed as paths in the underlying undirected graph;
\item the total weight of the trees is $D$;
\item the total weight crossing each link $e$, counted with traversal multiplicity, is at most $T c_e$.
\end{itemize}
It is attained by reducing and broadcasting along these trees.

If all switches are full, this is fractional Steiner tree packing. On any class of pairs $(G,\VG)$, computing $\Topt{AR}$
for all positive rational capacities is then polynomial-time equivalent to computing a minimum-cost Steiner tree connecting $\VG$ for all
nonnegative rational link costs. Both are NP-hard in general, but known to be polynomial in each of the following cases:
\begin{itemize}
\item $|\VG|=O(1)$~\cite{dreyfus1971steiner}  or $|\VS|=O(\log n)$ via enumerating switch subsets~\cite{kruskal1956shortest}; 
\item $G$ has treewidth $O(\log n)$~\cite{bodlaender2016approximation,bodlaender2015deterministic}, which includes topologies with laminar switch neighborhoods of logarithmic depth;
\item $G$ is planar and the GPUs lie on $O(1)$ faces~\cite{erickson1987send,kisfaludi2019faces};
\item $G$ has no $K_4$ minor rooted at four GPUs~\cite{groenland2024rooted}.
\end{itemize}
\end{theorem}

\begin{example}[Two-tier networks]\label{ex:twotier}
Let box $j=1,\dots,B$, $B\ge2$, have $s_j\ge2$ GPUs, each joined to the switch of box $j$ with capacity $d_j$ and to one
root switch with capacity $r_j$. Let the box switches be full.
\begin{enumerate}[label=(\alph*)]
\item If the root switch is full, then
\[
\Topt{AR}=D\,\max_j\max\Bigl\{\frac1{s_jr_j},\ \frac{s_j}{s_jr_j+(s_j-1)d_j}\Bigr\}.
\]
\item If the root switch is forward-only, then $\Topt{AR}$ is the maximum of the time in (a) and
\[
2D\,\max_{J\subseteq\{1,\dots,B\}}\frac{B-1+\sum_{j\in J}(s_j-1)}{\sum_{j=1}^Bs_jr_j+2\sum_{j\in J}(s_j-1)d_j}.
\]
If $s_j=s$, $r_j=r$ and $d_j=d$ for all $j$, then
\[
\Topt{AR}=\frac{2D}{B}\max\Bigl\{\frac{B-1}{s\,r},\ \frac{Bs-1}{s\,r+2(s-1)d}\Bigr\}.
\]
\end{enumerate}
\end{example}

\subsection{AllReduce as ReduceScatter(V)+AllGather(V)}\label{sec:rsag}
The usual way to do AllReduce is to run ReduceScatter(V), then AllGather(V). This raises a natural follow-up to the cases
where reduce+broadcast is optimal: when does running the two phases one after the other cost nothing compared with the
true optimum?

Exclusively consider $G$ is symmetric-duplex with \textbf{forward-only switches}, and every GPU holds $D$ bytes to be reduced. Define $\Tmin$ as the minimum of $\Topt{AGv}(\Dvec)$ over $\Dvec\ge0$ satisfying $D(V)=D$. By \cref{cor:agv}, $\Topt{AR}\le2\Tmin\le2\Topt{AG}$.

\begin{definition}[Tight cuts]\label{def:tight}
A \emph{cut} is a set $X\subseteq V$ with $0<|X\cap\VG|<N$, and its \emph{receiving side} is $\VG\setminus X$. For
AllGather, a cut $X$ is \emph{tight} if it minimizes
\[
\frac{c^+(X)}{|X\cap\VG|}
\]
over all cuts.
\end{definition}

\begin{theorem}[Equal shards]\label{thm:equal}
$\Topt{AR}=2\Topt{AG}$ if and only if every GPU lies on the receiving side of a tight cut for AllGather.
\end{theorem}

\begin{theorem}[Variable shards]\label{thm:variable}
\[
\Tmin=\max_{\mathcal Q}\frac{(|\mathcal Q|-1)\,D}{\sum_{A\in\mathcal Q}\cut(A)}
\]
over families $\mathcal Q$ of at least two disjoint nonempty subsets of $\VG$. Moreover,
$\Topt{AR}=2\Tmin$ if and only if some maximizing $\mathcal Q$ is a partition of $\VG$.
\end{theorem}

\begin{corollary}[Full GPU bandwidth]\label{cor:gpu}
Let $C=\sum_{v\in\VG}c^+(v)$ be the total GPU bandwidth. As we have forward-only switches, one always has the bounds \[
\Topt{AR}\ge\frac{2(N-1)D}{C},\qquad
\Topt{AG}\ge\frac{(N-1)D}{C},\qquad
\Tmin\ge\frac{(N-1)D}{C}.
\]
It is possible to demonstrate that:
\begin{enumerate}[label=(\alph*)]
\item If $c^+(v)$ is the same for all $v\in\VG$, then
\[
\Topt{AR}=2\cdot\frac{(N-1)D}{C}\iff\Topt{AG}=\frac{(N-1)D}{C}.
\]
\item If $c^+(v)\le \frac{C}{N-1}$ for all $v\in\VG$, then
\[
\Topt{AR}=2\cdot\frac{(N-1)D}{C}\iff\Tmin=\frac{(N-1)D}{C}.
\]
When these hold, the unique optimal shards are $D_v=D\bigl(1-(N-1)\,c^+(v)/C\bigr)$.
\end{enumerate}
\end{corollary}

\section{Scan}
Number the distinct GPUs with an ordering $g_1,\ldots,g_N$. GPU $g_j$ holds $x_j$, of $D$ bytes, and requires $y_j=x_1\oplus\dots\oplus x_j$ at end of operation, for all $j=1,\dots,N$. Analysis below applies to arbitrary $G$, $\Vm$ and $\Vc$.

\begin{definition}[Serial MCG]\label{def:serial}
The \emph{serial MCG} computes $y_j=y_{j-1}\oplus x_j$ for $j=2,\dots,N$ in order, starting from $y_1=x_1$. Each $y_j$
with $1<j<N$ is copied to its output and to the next merge.
\begin{center}
\begin{tikzpicture}[>=Stealth,semithick,font=\small,
 io/.style={circle,draw,minimum size=6.5mm,inner sep=0pt},
 mer/.style={rectangle,draw,fill=black!15,minimum size=5.5mm,inner sep=1pt},
 cop/.style={rectangle,draw,minimum size=5.5mm,inner sep=1pt},
 lab/.style={above,font=\scriptsize}]
\node[io] (x1) at (0,0) {$x_1$};      \node[io] (y1) at (0,-1.1) {$y_1$};
\node[mer] (m2) at (1.8,0) {$\oplus$}; \node[cop] (c2) at (3.4,0) {$\bullet$};
\node[mer] (m3) at (5.2,0) {$\oplus$}; \node[cop] (c3) at (6.8,0) {$\bullet$};
\node (dots) at (8.5,0) {$\cdots$};    \node[mer] (mN) at (10.4,0) {$\oplus$};
\node[io] (x2) at (1.8,1.1) {$x_2$};  \node[io] (y2) at (3.4,-1.1) {$y_2$};
\node[io] (x3) at (5.2,1.1) {$x_3$};  \node[io] (y3) at (6.8,-1.1) {$y_3$};
\node[io] (xN) at (10.4,1.1) {$x_N$}; \node[io] (yN) at (10.4,-1.1) {$y_N$};
\foreach \p/\q in {x1/y1,x2/m2,x3/m3,xN/mN,c2/y2,c3/y3,mN/yN} \draw[->] (\p)--(\q);
\foreach \p/\q/\t in {x1/m2/y_1,m2/c2/y_2,c2/m3/y_2,m3/c3/y_3,c3/dots/y_3,dots/mN/y_{N-1}}
 \draw[->] (\p)--node[lab]{$\t$}(\q);
\end{tikzpicture}
\end{center}
In a placement, $\vm_j$ and $\vc_j$ are the locations of the nodes that compute and copy $y_j$.
\end{definition}

\begin{theorem}[One MCG suffices]\label{thm:serial}
For all link price assignments $\{\ell_e\}_e\ge0$, some placed serial MCG has minimum cost among all placed MCGs for Scan. Hence $\Topt{Scan}$ is attained by placed serial MCGs.
\end{theorem}

\begin{theorem}[Algorithm (Scan)]\label{thm:scanalg}
$\Topt{Scan}$, and an optimal schedule with $O(N(m+n))$ placed MCGs, are
computable in polynomial time by a linear program with $O(N(m+n))$ variables. This can be solved exactly in expected $O(m^{4+o(1)})$ real arithmetic operations, for polynomially bounded integer capacities.
\end{theorem}

\section{General Collectives}\label{sec:gen}

\begin{theorem}[Prescribed MCG]\label{thm:prescribed}
Fix a nonnegative integer $w$. If every block has a prescribed MCG whose underlying undirected graph has treewidth
at most $w$, then an optimal schedule using only placements of these MCGs, if one exists, is computable in polynomial time.
\end{theorem}

\begin{theorem}[Data redistribution and Resharding]\label{thm:reshard}
Let each block $k$ consist of a single input $x_k$ of $D_k$ bytes,
with initial holders $\varnothing\ne V_{\mathrm{hold}}(k)\subseteq\VG$ and required
receivers $V_{\mathrm{recv}}(k)\subseteq\VG$. Suppose that only GPUs in
$V_{\mathrm{hold}}(k)\cup V_{\mathrm{recv}}(k)$ may copy $x_k$, and all other GPUs and switches may only forward. Then the optimal bandwidth time is computable in polynomial time and equals
\[
\max_{\substack{\ell\in\mathbb R_{\ge0}^E\\\ell\ne0}}
\frac{\sum_k D_k\,\mathrm{cost}_k(\ell)}{\sum_{e\in E}c_e\ell_e},
\]
where $\ell_e$ is a nonnegative price per byte transmitted on link $e$,
and $\mathrm{cost}_k(\ell)$ is the minimum cost of a placed MCG for
one byte of block $k$. Equivalently, $\mathrm{cost}_k(\ell)$ is the
minimum weight of a spanning out-tree on
$V_{\mathrm{hold}}(k)\cup V_{\mathrm{recv}}(k)$ in the shortest-path
metric induced by $\ell$, with all initial holders contracted into a single root. Note one holder and one receiver per block give AllToAllV.
\end{theorem}

\section{Conclusions and Next Steps}
This paper derives and proves maximal bandwidth characterization for the AllGatherV, AllReduce, and Scan collectives, providing the first complete set of results covering all commonly used collectives. It introduces merge-copy graphs on collective design to reach bandwidth optimality, and show that using only graph-theoretic spanning trees has systematic gaps. It reduces the complexity of bandwidth-optimal AllGather generation algorithms from the state-of-the-art $O(N^8)$ to $O(NM^{1+o(1)})$, where $N$ and $M$ are the number of nodes and edges in the network, and designs $O(m^{3+o(1)})$ algorithm for AllReduce and $O(m^{4+o(1)})$ algorithm for Scan.

There are multiple directions for next steps. First, effective generation of schedules for not only bandwidth optimal, but also delay optimal is a key next step. Second, it is important to fully implement and evaluate the systems.

\section*{Acknowledgments}
The author used generative AI tools to assist with
proof exploration, mathematical derivations,
Lean formalization, and exposition.

\nocite{*}
\bibliographystyle{plain}
\bibliography{refs}

@inproceedings{sccl,
  author    = {Zixian Cai and Zhengyang Liu and Saeed Maleki and Madanlal Musuvathi and Todd Mytkowicz and Jacob Nelson and Olli Saarikivi},
  title     = {Synthesizing Optimal Collective Algorithms},
  booktitle = {Proceedings of the 26th ACM SIGPLAN Symposium on Principles and Practice of Parallel Programming (PPoPP)},
  pages     = {62--75},
  year      = {2021},
  doi       = {10.1145/3437801.3441620}
}

@inproceedings{taccl,
  author    = {Aashaka Shah and Vijay Chidambaram and Meghan Cowan and Saeed Maleki and Madan Musuvathi and Todd Mytkowicz and Jacob Nelson and Olli Saarikivi and Rachee Singh},
  title     = {{TACCL}: Guiding Collective Algorithm Synthesis using Communication Sketches},
  booktitle = {20th USENIX Symposium on Networked Systems Design and Implementation (NSDI)},
  pages     = {593--612},
  year      = {2023}
}

@inproceedings{teccl,
  author    = {Xuting Liu and Behnaz Arzani and Siva Kesava Reddy Kakarla and Liangyu Zhao and Vincent Liu and Miguel Castro and Srikanth Kandula and Luke Marshall},
  title     = {Rethinking Machine Learning Collective Communication as a Multi-Commodity Flow Problem},
  booktitle = {Proceedings of the ACM SIGCOMM 2024 Conference},
  year      = {2024},
  doi       = {10.1145/3651890.3672249}
}

@inproceedings{tacos,
  author    = {William Won and Midhilesh Elavazhagan and Sudarshan Srinivasan and Swati Gupta and Tushar Krishna},
  title     = {{TACOS}: Topology-Aware Collective Algorithm Synthesizer for Distributed Machine Learning},
  booktitle = {57th IEEE/ACM International Symposium on Microarchitecture (MICRO)},
  year      = {2024},
  doi       = {10.1109/MICRO61859.2024.00068}
}

@inproceedings{syccl,
  author    = {Jiamin Cao and Shangfeng Shi and Jiaqi Gao and Weisen Liu and Yifan Yang and Yichi Xu and Zhilong Zheng and Yu Guan and Kun Qian and Ying Liu and Mingwei Xu and Tianshu Wang and Ning Wang and Jianbo Dong and Binzhang Fu and Dennis Cai and Ennan Zhai},
  title     = {{SyCCL}: Exploiting Symmetry for Efficient Collective Communication Scheduling},
  booktitle = {Proceedings of the ACM SIGCOMM 2025 Conference},
  pages     = {645--662},
  year      = {2025},
  doi       = {10.1145/3718958.3750499}
}

@inproceedings{bfb,
  author    = {Liangyu Zhao and Siddharth Pal and Tapan Chugh and Weiyang Wang and Jason Fantl and Prithwish Basu and Joud Khoury and Arvind Krishnamurthy},
  title     = {Efficient Direct-Connect Topologies for Collective Communications},
  booktitle = {22nd USENIX Symposium on Networked Systems Design and Implementation (NSDI)},
  pages     = {705--737},
  year      = {2025}
}

@inproceedings{optccl,
  author    = {Richard Shapley and Rachit Agarwal and David B. Shmoys},
  title     = {{OptCCL}: Scalable Synthesis of Optimal Collective Communication Algorithms},
  booktitle = {Proceedings of the ACM SIGCOMM 2026 Conference},
  pages     = {177--189},
  year      = {2026},
  doi       = {10.1145/3789240.3829207}
}

@inproceedings{blink,
  author    = {Guanhua Wang and Shivaram Venkataraman and Amar Phanishayee and Nikhil Devanur and Jorgen Thelin and Ion Stoica},
  title     = {Blink: Fast and Generic Collectives for Distributed {ML}},
  booktitle = {Proceedings of Machine Learning and Systems 2 (MLSys)},
  year      = {2020}
}

@inproceedings{multitree,
  author    = {Jiayi Huang and Pritam Majumder and Sungkeun Kim and Abdullah Muzahid and Ki Hwan Yum and Eun Jung Kim},
  title     = {Communication Algorithm-Architecture Co-Design for Distributed Deep Learning},
  booktitle = {48th ACM/IEEE Annual International Symposium on Computer Architecture (ISCA)},
  pages     = {181--194},
  year      = {2021},
  doi       = {10.1109/ISCA52012.2021.00023}
}

@inproceedings{forestcoll,
  author    = {Liangyu Zhao and Saeed Maleki and Yuanhong Wang and Zezhou Wang and Ziyue Yang and Hossein Pourreza and Arvind Krishnamurthy},
  title     = {{ForestColl}: Throughput-Optimal Collective Communications on Heterogeneous Network Fabrics},
  booktitle = {23rd USENIX Symposium on Networked Systems Design and Implementation (NSDI)},
  pages     = {2065--2093},
  year      = {2026}
}

@misc{dualcoll,
  author       = {Namir Ballan and Reuven Cohen},
  title        = {{DualColl}: Throughput-Optimal Bandwidth-Bound Collective Communications via Fractional Tree Packing},
  howpublished = {arXiv:2610.15704},
  year         = {2026}
}

@article{dreyfus1971steiner,
  author = {Dreyfus, S. E. and Wagner, R. A.},
  title = {The {Steiner} Problem in Graphs},
  journal = {Networks},
  year = {1971}, volume = {1}, number = {3}, pages = {195--207},
  doi = {10.1002/net.3230010302}
}

@article{kruskal1956shortest,
  author = {Kruskal, Jr., Joseph B.},
  title = {On the Shortest Spanning Subtree of a Graph and the Traveling Salesman Problem},
  journal = {Proceedings of the American Mathematical Society},
  year = {1956}, volume = {7}, number = {1}, pages = {48--50},
  doi = {10.1090/S0002-9939-1956-0078686-7}
}

@article{bodlaender2016approximation,
  author = {Bodlaender, Hans L. and Drange, P{\aa}l Gr{\o}n{\aa}s and
            Dregi, Markus Sortland and Fomin, Fedor V. and
            Lokshtanov, Daniel and Pilipczuk, Micha{\l}},
  title = {A {$c^k n$} 5-Approximation Algorithm for Treewidth},
  journal = {SIAM Journal on Computing},
  year = {2016}, volume = {45}, number = {2}, pages = {317--378},
  doi = {10.1137/130947374}
}

@article{bodlaender2015deterministic,
  author = {Bodlaender, Hans L. and Cygan, Marek and Kratsch, Stefan and Nederlof, Jesper},
  title = {Deterministic Single Exponential Time Algorithms for Connectivity Problems Parameterized by Treewidth},
  journal = {Information and Computation},
  year = {2015}, volume = {243}, pages = {86--111},
  doi = {10.1016/j.ic.2014.12.008}
}

@article{erickson1987send,
  author = {Erickson, Ranel E. and Monma, Clyde L. and Veinott, Jr., Arthur F.},
  title = {Send-and-Split Method for Minimum-Concave-Cost Network Flows},
  journal = {Mathematics of Operations Research},
  year = {1987}, volume = {12}, number = {4}, pages = {634--664},
  doi = {10.1287/moor.12.4.634}
}

@inproceedings{kisfaludi2019faces,
  author = {Kisfaludi-Bak, S{\'a}ndor and Nederlof, Jesper and van Leeuwen, Erik Jan},
  title = {Nearly {ETH}-Tight Algorithms for Planar {Steiner} Tree with Terminals on Few Faces},
  booktitle = {Proceedings of the Thirtieth Annual {ACM-SIAM} Symposium on Discrete Algorithms ({SODA})},
  year = {2019}, pages = {1015--1034},
  doi = {10.1137/1.9781611975482.63}
}

@inproceedings{groenland2024rooted,
  author = {Groenland, Carla and Nederlof, Jesper and Koana, Tomohiro},
  title = {A Polynomial Time Algorithm for {Steiner} Tree When Terminals Avoid a Rooted {$K_4$}-Minor},
  booktitle = {19th International Symposium on Parameterized and Exact Computation ({IPEC} 2024)},
  series = {Leibniz International Proceedings in Informatics (LIPIcs)},
  volume = {321}, year = {2024}, pages = {12:1--12:17},
  publisher = {Schloss Dagstuhl -- Leibniz-Zentrum f{\"u}r Informatik},
  doi = {10.4230/LIPIcs.IPEC.2024.12}
}

@incollection{pfEdmonds,
  author = {Jack Edmonds},
  title = {Edge-disjoint branchings},
  booktitle = {Combinatorial Algorithms},
  editor = {Randall Rustin},
  publisher = {Algorithmics Press},
  pages = {91--96}, year = {1973}
}

@article{pfBranch,
  author = {Jack Edmonds},
  title = {Optimum branchings},
  journal = {Journal of Research of the National Bureau of Standards, Section B},
  volume = {71B}, pages = {233--240}, year = {1967}
}

@techreport{pfGM,
  author = {Harold N. Gabow and K. S. Manu},
  title = {Packing Algorithms for Arborescences (and Spanning Trees) in Capacitated Graphs},
  institution = {University of Colorado at Boulder}, year = {1995},
  number = {\href{https://spl.cde.state.co.us/artemis/ucbserials/ucb51110internet/1995/ucb51110773internet.pdf}{CU-CS-773-95}}
}

@misc{pfGH,
  author = {Amir Abboud and Rasmus Kyng and Jason Li and Debmalya Panigrahi and Probst Gutenberg, Maximilian and Thatchaphol Saranurak and Weixuan Yuan and Wuwei Yuan},
  title = {Deterministic Almost-Linear-Time {Gomory--Hu} Trees},
  howpublished = {\href{https://arxiv.org/abs/2507.20354}{arXiv:2507.20354}}, year = {2025}
}

@misc{pfCut,
  author = {Henry Fleischmann and Jason Li and Thatchaphol Saranurak and Benyu Wang},
  title = {Directed Global Minimum Cut in Almost-Linear Time},
  howpublished = {\href{https://arxiv.org/abs/2610.10898}{arXiv:2610.10898}}, year = {2026}
}

@misc{pfPacking,
  author = {Henry Fleischmann and Thatchaphol Saranurak and Benyu Wang and Zhaienhe Zhou},
  title = {Exact (Min-Cost) Arborescence Packing and Tree Packing in Almost-Linear Time},
  howpublished = {\href{https://arxiv.org/abs/2612.22926}{arXiv:2612.22926}}, year = {2026}
}

@misc{pfFlow,
  author = {van den Brand, Jan and Li Chen and Rasmus Kyng and Yang P. Liu and Richard Peng and Probst Gutenberg, Maximilian and Sushant Sachdeva and Aaron Sidford},
  title = {A Deterministic Almost-Linear Time Algorithm for Minimum-Cost Flow},
  howpublished = {\href{https://arxiv.org/abs/2309.16629}{arXiv:2309.16629}}, year = {2023}
}

@misc{pfDyn,
  author = {van den Brand, Jan and Li Chen and Rasmus Kyng and Yang P. Liu and Simon Meierhans and Probst Gutenberg, Maximilian and Sushant Sachdeva},
  title = {Almost-Linear Time Algorithms for Decremental Graphs: Min-Cost Flow and More via Duality},
  howpublished = {\href{https://arxiv.org/abs/2407.10830}{arXiv:2407.10830}}, year = {2024}
}

@misc{pfBalance,
  author = {Bin Cui and Hanqing Li and Xupeng Miao and Haoze Wang},
  title = {Partially Dynamic Single-Source Shortest Paths in Almost-Linear Time},
  howpublished = {\href{https://arxiv.org/abs/2610.07468v2}{arXiv:2610.07468v2}}, year = {2026}
}

@misc{pfCP,
  author = {Haotian Jiang and Yin Tat Lee and Zhao Song and Sam Chiu-wai Wong},
  title = {An Improved Cutting Plane Method for Convex Optimization, Convex-Concave Games and its Applications},
  howpublished = {\href{https://arxiv.org/abs/2004.04250}{arXiv:2004.04250}}, year = {2020}
}

@book{pfGLS,
  author = {Martin Gr{\"o}tschel and L{\'a}szl{\'o} Lov{\'a}sz and Alexander Schrijver},
  title = {Geometric Algorithms and Combinatorial Optimization},
  publisher = {Springer}, year = {1988}
}

@article{pfMehlhorn,
  author = {Kurt Mehlhorn},
  title = {A faster approximation algorithm for the {Steiner} problem in graphs},
  journal = {Information Processing Letters},
  volume = {27}, number = {3}, pages = {125--128}, year = {1988},
  doi = {10.1016/0020-0190(88)90066-X}
}

@article{pfST,
  author = {Daniel D. Sleator and Robert Endre Tarjan},
  title = {A data structure for dynamic trees},
  journal = {Journal of Computer and System Sciences},
  volume = {26}, number = {3}, pages = {362--391}, year = {1983},
  doi = {10.1016/0022-0000(83)90006-5}
}

@misc{pfAPIs,
  key = {Collective operations},
  title = {Collective operation specifications and interfaces},
  howpublished = {\href{https://www.mpi-forum.org/docs/mpi-4.1/mpi41-report.pdf}{MPI 4.1},
  \href{https://docs.nvidia.com/deeplearning/nccl/archives/nccl_2303/user-guide/docs/usage/collectives.html}{NCCL 2.30.3},
  \href{https://openxla.org/xla/operation_semantics}{OpenXLA},
  \href{https://www.hiascend.com/document/detail/en/CANNCommunityEdition/910/commlib/hcclug/docs/en/api_ref/comm_op_interface/HcclReduceScatterV.md}{HCCL 9.1},
  \href{https://rocm.docs.amd.com/projects/rccl/en/latest/what-is-rccl.html}{RCCL},
  \href{https://oneapi-spec.uxlfoundation.org/specifications/oneapi/latest/elements/oneccl/source/spec/collective_operations}{oneCCL},
  \href{https://github.com/flagos-ai/FlagCX/blob/main/flagcx/include/flagcx.h}{FlagCX}}
}

@article{shoeybi2019megatron,
  title={{Megatron-LM}: Training Multi-Billion Parameter Language
         Models Using Model Parallelism},
  author={Shoeybi, Mohammad and Patwary, Mostofa and Puri, Raul
          and LeGresley, Patrick and Casper, Jared and Catanzaro, Bryan},
  journal={arXiv preprint arXiv:1909.08053},
  year={2019}
}

@inproceedings{korthikanti2023reducing,
  author = {Vijay Anand Korthikanti and Jared Casper and Sangkug Lym
            and Lawrence McAfee and Michael Andersch
            and Mohammad Shoeybi and Bryan Catanzaro},
  title = {Reducing Activation Recomputation in Large Transformer Models},
  booktitle = {Proceedings of Machine Learning and Systems},
  volume = {5},
  pages = {341--353},
  year = {2023}
}

@misc{zhou2026computationrateallreduce,
      title={On the Computation Rate of All-Reduce}, 
      author={Yufeng Zhou and Hua Sun},
      year={2026},
      eprint={2602.22482},
      archivePrefix={arXiv},
      primaryClass={cs.IT},
      url={https://arxiv.org/abs/2602.22482}, 
}

\clearpage
\begin{appendices}
\section{Fluid Model Extension}\label{sec:lat}

Assume $\VS=\varnothing$ and $\alpha_e=\alpha>0$ on all links. ``Large $D$'' means $D$ above a threshold depending on $G$ and $\alpha$.

\begin{definition*}[Box network]
The \emph{box network} has $B\ge2$ boxes of $s\ge2$ GPUs. GPU $i$ of each box is linked to
GPU $i$ of every other box with capacity $r/(B-1)$ in each direction. Any two GPUs of the
same box are linked with capacity $d\ge rB/(B-1)$ in each direction.
\end{definition*}

\subsection{AllGather}

Every GPU holds $D/N$ bytes, and $s_{\max}$ is the largest size of the receiving side of a tight cut
(\cref{def:tight}).

\begin{theorem}[AllGather]\label{thm:aglat}
\leavevmode
\begin{enumerate}[label=(\alph*)]
\item If $\Topt{AG}\ge\alpha/s_{\max}$, then
$\Tlat{AG}\ge\Topt{AG}+\bigl(2-\tfrac1{s_{\max}}\bigr)\alpha$.
\item If $G$ is Eulerian, then $\Tlat{AG}=\Topt{AG}+\alpha$ for all large $D$ if and only if $s_{\max}=1$.
\item If $G$ is Eulerian, $s_{\max}\ge2$, and every tight receiving side of size at least two has size $s_{\max}$, then $\Tlat{AG}\geq\Topt{AG}+\bigl(2-\frac1{s_{\max}}\bigr)\alpha$ for large enough $D$, with equality if and only if, in each such set $A$, all $v\in A$ receive the same total capacity from outside $A$, and $c_{uv}\ge c^-(A)/|A|$ for all distinct $u,v\in A$.
\item $\Tlat{AG}\le\Topt{AG}+h\alpha$ for every $D$, where $h$ is the depth of any bandwidth-optimal schedule by spanning out-trees.
\item On the box network,
\[
\Tlat{AG}=\frac{(B-1)D}{Nr}+\Bigl(2-\frac1s\Bigr)\alpha
\qquad\text{whenever this is at least }3\alpha .
\]
\end{enumerate}
\end{theorem}

\subsection{AllReduce}

Every GPU holds $D$ bytes, and $G$ is symmetric-duplex. Tight partitions minimize the partition ratio in \cref{thm:ar}.

\begin{theorem}[AllReduce]\label{thm:arlat}
\leavevmode
\begin{enumerate}[label=(\alph*)]
\item If $\Topt{AR}\ge2\alpha$, then for every tight partition $\Pi$,
\[
\Tlat{AR}\ \ge\ \Topt{AR}+\Biggl(3-2\,\frac{\sum_{A\in\Pi}c^+(A)/|A|}{\sum_{A\in\Pi}c^+(A)}\Biggr)\alpha .
\]
\item $\Tlat{AR}=\Topt{AR}+\alpha$ for all large $D$ if and only if the partition of $\VG$ into single GPUs
is the only tight partition. Equivalently,
\[
\frac{1}{|A|-1}\sum_{\substack{(u,v)\in E\\u,v\in A}}c_{uv}\ <\ \frac{1}{N-1}\sum_{(u,v)\in E}c_{uv}\qquad\text{for all }A\subsetneq\VG,\ |A|\ge2 .
\]
\item $\Tlat{AR}\le\Topt{AR}+\Delta\alpha$ for every $D$, where $\Delta$ is the largest diameter of a tree
in any optimal tree packing for $\Phi$.
\item On the box network, for all large $D$,
\[
\Tlat{AR}=\frac{2(B-1)D}{Nr}+\Bigl(3-\frac2s\Bigr)\alpha .
\]
\end{enumerate}
\end{theorem}

\section{Cross-Slice Coding}
Here we return to zero delay and allow switches. Assume fixed-size abelian group symbols.
\begin{example}[Coding across slices]\label{ex:coding}
GPU $v_0$ is linked to full switches $u_1,u_2,u_3$, and GPU $v_i$ to the two switches $u_j$ with $j\ne i$, for
$i=1,2,3$. All $18$ directed links have capacity $1$. Consider AllReduce with two slices, where $v_i$ holds
$a_i,b_i$, and $a=\sum_ia_i$, $b=\sum_ib_i$.
\begin{center}
\begin{tikzpicture}[>=Stealth,semithick,font=\small,
 gpu/.style={circle,draw,minimum size=7mm,inner sep=0pt},
 sw/.style={rectangle,draw,fill=black!7,minimum size=6mm,inner sep=1pt},
 lab/.style={fill=white,inner sep=1pt,font=\scriptsize}]
\foreach \o/\k in {0/R,7.6/B}{
 \begin{scope}[shift={(\o,0)}]
 \node[gpu] (x\k) at (2.4,3.6) {$v_0$};
 \foreach \j in {1,2,3} \node[sw] (s\j\k) at (2.4*\j-2.4,2) {$u_\j$};
 \foreach \i in {1,2,3} \node[gpu] (y\i\k) at (2.4*\i-2.4,0) {$v_\i$};
 \end{scope}}
\foreach \j in {1,2,3} \draw[->] (s\j R)--(xR);
\foreach \i/\j in {1/2,1/3,2/1,2/3,3/1,3/2} \draw[->] (y\i R)--(s\j R);
\node[font=\scriptsize,align=left] at (0,-.8) {$u_2$: $b_1-a_1$\\ $u_3$: $a_1$};
\node[font=\scriptsize,align=left] at (2.4,-.8) {$u_1$: $a_2-b_2$\\ $u_3$: $b_2$};
\node[font=\scriptsize,align=left] at (4.8,-.8) {$u_1$: $a_3$\\ $u_2$: $b_3$};
\draw[->] (xB)--node[lab]{$a$}(s1B);
\draw[->] (xB)--node[lab]{$b$}(s2B);
\draw[->] (xB)--node[lab]{$a+b$}(s3B);
\foreach \i/\j in {1/2,1/3,2/1,2/3,3/1,3/2} \draw[->] (s\j B)--(y\i B);
\node[font=\scriptsize,align=left] at (7.6,-.8) {$u_2$: $b$\\ $u_3$: $a+b$};
\node[font=\scriptsize,align=left] at (10,-.8) {$u_1$: $a$\\ $u_3$: $a+b$};
\node[font=\scriptsize,align=left] at (12.4,-.8) {$u_1$: $a$\\ $u_2$: $b$};
\node at (2.4,-1.55) {Reduce to $v_0$ (sent by $v_i$)};
\node at (10,-1.55) {Broadcast from $v_0$ (received by $v_i$)};
\end{tikzpicture}
\end{center}
\begin{itemize}
\item \emph{Non-interacting slices.} By \cref{thm:full}, it suffices to consider trees. A tree connecting the four GPUs has at least $5$ links, so each slice needs
$5$ link traversals to reduce and $5$ to broadcast. The rate is at most $18/(5+5)=9/5$, which is attained.
\item \emph{Coded, if $\oplus$ has an inverse.} Each switch forwards the sum of what it receives. In the reduction, $v_0$ adds its own
input to the values from $u_1$ and $u_3$ to obtain $a$, and to those from $u_2$ and $u_3$ to obtain $b$. In the
broadcast, each $v_i$ recovers $a$ and $b$ from its two values. Each phase takes $9$ link traversals for two slices, or
$4.5$ per slice. The rate is $18/(4.5+4.5)=2$.
\end{itemize}
\end{example}
\raggedbottom
\newenvironment{pfstatement}[2][Theorem]{%
  \par\noindent\begin{minipage}{\linewidth}%
  \textbf{#1~\ref{#2}}\enspace\textnormal{(restated).}\enspace
  \itshape\ignorespaces
}{\par\end{minipage}\par}

\newcounter{pfalgorithm}
\newcounter{pfline}
\newlength{\pfindent}
\newcommand{\pfcall}[1]{\textsc{#1}}
\newcommand{\pfstep}[2][0]{%
  \stepcounter{pfline}%
  \par\noindent\hangindent=\dimexpr 2.2em+#1\pfindent\relax
  \makebox[1.4em][r]{\scriptsize\color{black!65}\arabic{pfline}}%
  \hspace*{\dimexpr .8em+#1\pfindent\relax}#2\par}
\newenvironment{pfcode}[2]{%
  \par\addvspace{.5\baselineskip}\noindent
  \begin{minipage}{\linewidth}\small\raggedright
  \setlength{\pfindent}{1.5em}\setlength{\parskip}{0pt}%
  \refstepcounter{pfalgorithm}\label{#1}\setcounter{pfline}{0}%
  \hrule height .7pt\vskip 3pt
  \textbf{Algorithm~\thepfalgorithm}\quad #2\par
  \vskip 3pt\hrule height .35pt\vskip 3pt
  \setlength{\baselineskip}{11pt}\ignorespaces
}{%
  \vskip 3pt\hrule height .7pt\end{minipage}\par
  \addvspace{.45\baselineskip}\ignorespacesafterend}

\colorlet{pfteal}{teal!73!black}
\newcommand{\pfpicture}[1]{%
  \includegraphics[page=#1,trim=1bp 1bp 1bp 1bp]{proofs/diagrams.pdf}}
\newenvironment{pfdiagram}[2]{%
  \par\addvspace{.55\baselineskip}\noindent
  \begin{minipage}{\linewidth}\centering
  \refstepcounter{figure}\label{#1}%
  \def\pfcaption{#2}\ignorespaces
}{%
  \par\vspace{2pt}%
  {\small\textbf{Figure~\thefigure.}\enspace\pfcaption\par}%
  \end{minipage}\par\addvspace{.6\baselineskip}\ignorespacesafterend}
\newcommand{\pflengthcap}[2]{\ensuremath{#1\mkern1mu{\mid}\mkern1mu{\color{pfteal}#2}}}

\section{AllGatherV and its reversals}\label{pf:agv}

\begin{pfstatement}{thm:agv}
Let $G$ be Eulerian. GPU $v$ starts with $D_v\ge0$ bytes that every GPU
must receive. For arbitrary switch capabilities,
\[
 \Topt{AGv}(\Dvec)=
 \max_{\substack{X\subseteq V\\0<|X\cap\VG|<N}}
 \frac{D(X)}{c^+(X)},\qquad D(X)=\sum_{v\in X\cap\VG}D_v .
\]
Spanning out-trees on the GPUs attain this time using switches only as relays.
\end{pfstatement}

\subsection{Packing and pricing in the fluid model}\label{pf:packing}

Throughout the proofs, a slice uses a finite placed MCG with one path for
each required input--output pair and none otherwise. Count every physical
traversal, including repeated uses of a link. Local operations at permitted
sites are free. We assume $N\ge2$, feasible deliveries and positive total
volume, omitting zero-volume blocks. Slices are independently divisible
except in the coded example.

For block $k$ let $\Sigma_k$ be the set of routed patterns for one slice.
Write $a_e(\sigma)$ for the number of traversals of $e$ and $z_{k,\sigma}$
for the volume assigned to $\sigma$. At zero delay,
\begin{equation}\label{pf:lp}
 T^\star=\min_{\substack{z\ge0\\\sum_{\sigma\in\Sigma_k} z_{k,\sigma}=D_k\ \forall k}}
 \max_e\frac{\sum_{k,\sigma} z_{k,\sigma}a_e(\sigma)}{c_e}
 =\max_{\ell\ge0,\ c\cdot\ell\le1}
 \sum_k D_k\min_{\sigma\in\Sigma_k}\ell\cdot a(\sigma).
\end{equation}
Integrating link usage gives the first lower bound. Conversely, stream each
pattern at rate $z_{k,\sigma}/T$ on each of its wire occurrences.
Equal cumulative fractions respect every dependency. All-local patterns take
zero time. By Dickson's lemma only finitely many coordinatewise minimal
vectors in $\mathbb N^m$ matter. The second equality now follows from finite
LP duality. The same argument applies to a restricted set of patterns.

\subsection{Cut lower bound and the source construction}

Every byte originating in $X$ must leave $X$ if a GPU lies outside it.
This gives the claimed lower bound. For rational data let $T$ be the maximum
ratio. Choose $P,Q$ with $T=P/Q$ so that $Pc_e$ and $QD_v$ are integers.
Use the directed graph of Figure~\ref{fig:pfsource} with one source arc
per scaled unit, for a total of $K=QD$.

\begin{pfdiagram}{fig:pfsource}{Source construction at trial time $P/Q$.
On the left, dividing by $Q$ gives the unscaled volumes. On the right,
balance makes every source cut cost twice its directed value.}
\pfpicture{1}
\end{pfdiagram}

Every set $Y\subseteq V$ meeting the GPUs has ingress at least $K$ in
this augmented graph. Indeed, its physical ingress covers the units
originating outside $Y$ by the bound for $V\setminus Y$, and the source
arcs supply the rest. With no switches this condition already suffices by
Edmonds' branching theorem~\cite{pfEdmonds}, even without balance. We show
how to eliminate the switches while preserving the condition.

\subsection{Eliminating switches by splitting off arcs}\label{pf:splitting}

Let $d(X)$ be the physical ingress in scaled units. By balance it also
equals the egress. Applying the source condition on the side containing
GPU $a$ gives the equivalent symmetric system
\[
 d(X)\ge h_a(X):=\#\{\text{units whose origins are separated from }a
                     \text{ by }X\}
 \qquad(X\subseteq V,\ a\in\VG).
\]
Call $X$ tight if equality holds for some witness $a$.

\paragraph{Uncrossing with two witnesses.}
Let $X,Y$ be tight with witnesses $a,b$. We can choose a pair $(P,Q)$,
either $(X\cap Y,X\cup Y)$ or $(X\setminus Y,Y\setminus X)$, and
$s,t\in\{a,b\}$ so that
\[
 h_a(X)+h_b(Y)\le h_s(P)+h_t(Q)\le d(P)+d(Q)\le d(X)+d(Y).
\]
For the first inequality record membership in $X,Y$ by two bits and put
$(i,j)=(1_{a\in X},1_{b\in Y})$. If either witness has bits $(i,j)$,
use it twice and take intersection and union for $i=j$, differences
otherwise. If neither does, the witnesses have bits $(i,1-j),(1-i,j)$.
Use $(s,t)=(a,b)$ for $i=1$ and $(b,a)$ otherwise, and take differences
for $i=j$, intersection and union otherwise. In each case the inequality
holds separately for origins with bits $00,01,10,11$.

The last inequality follows by counting crossings in $2d$, the undirected
cut counting both arc orientations. For differences it is strict if an
arc joins $X\cap Y$ to the exterior of $X\cup Y$. Since the two ends of
the displayed chain agree, both new sides are tight and this strict case
is impossible.

\paragraph{An admissible pair.}
Fix an arc $u\to w$ into a switch. Tight sides containing $u$ but not $w$
are closed under union, since the arc rules out differences. If any exist,
let $Z$ be their union. Some exit $w\to v$ has $v\notin Z$, or adding $w$
to $Z$ would strictly decrease its egress without changing its demand.
If the family is empty use any exit, which exists by balance.

\begin{pfdiagram}{fig:pfsplit}{Splitting at $w$.
The shaded side is tight. A shortcut ending at $v'$ would remove one unit
of its egress. The shortcut to $v$ preserves it.}
\pfpicture{2}
\end{pfdiagram}

Apply the split in Figure~\ref{fig:pfsplit} and discard any resulting loop.
Balance persists. Up to complementation, only sides containing $u,v$ and
avoiding $w$ lose a unit. None is tight, so integrality preserves all
inequalities. Repetition exhausts the switches.

\subsection{Packing, lifting and reversal}

Edmonds' theorem now packs $K$ arc-disjoint spanning out-trees from $r$
in the unit expansion. Each uses exactly one source arc since there are
only $K$. Delete $r$, expand the shortcuts and undo scaling. Every shortcut
uses its own physical capacity units, so the lifted routes fit simultaneously.
For real data approximate the budgets and demands in the rational polyhedral
cone of receiving inequalities and, when needed, balance. Erase cycles in
routes and pass to a convergent subsequence of weights on the finitely many
remaining patterns. This proves attainment.

\begin{pfstatement}[Corollary]{cor:agv}
On an Eulerian network, with the same cuts as in Theorem~\ref{thm:agv},
\[
 \Topt{AG}=\Topt{RS}=\frac DN\max_X\frac{|X\cap\VG|}{c^+(X)},\qquad
 \Topt{B}=\Topt{R}=D\max_{X\ni u}\frac1{c^+(X)},\qquad
 \Topt{RSv}(\Dvec)=\max_X\frac{D(X)}{c^-(X)}=\Topt{AGv}(\Dvec).
\]
The reductions use reversed trees built on the transpose.
\end{pfstatement}

Substitute equal shards or concentrate the volume at $u$.
Reversing a slice exchanges inputs with outputs and copies with merges,
including their permissions. The transpose is Eulerian and exchanges
ingress with egress. Thus applying the theorem there gives both a lower
bound and attaining reversed trees here. Switches still only forward.

\section{Constructing an optimal AllGatherV schedule}\label{pf:agalg}

\begin{pfstatement}{thm:agalg}
Assume $G$ is Eulerian, $|\VS|=O(N)$, and capacities and shard sizes are
integers bounded by $N^{O(1)}$. The expected times are
\begin{enumerate}[label=(\alph*)]
\item $m^{1+o(1)}$ to compute $\Topt{AGv}(\Dvec)$, and
\item $O(Nm^{1+o(1)}+m^2)$ to produce an optimal schedule of
$O(\min\{m,N^2\})$ weighted GPU out-trees without their physical routes
using ordinary graph searches. With the tree reporting procedure below,
the expected time in (b) is $Nm^{1+o(1)}$.
\end{enumerate}
\end{pfstatement}

We work with capacities in binary, aggregating parallel arcs. The unit
expansion in the existence proof could be polynomially larger than the
input, so applying the unit-capacity algorithm of~\cite[Theorem 1.1]{pfPacking}
directly would not give these bounds. We first compute the exact time,
then split off the switches and pack the resulting graph in batches.
Only the last step needs the faster tree search.

\subsection{Algorithm for the exact value, part (a)}\label{pf:ag-value}

At time $P/Q$ the test from Appendix~\ref{pf:agv} asks whether every
$r$--GPU cut has capacity at least $K=QD$. Use the undirected graph
in Figure~\ref{fig:pfsource}. The physical weight crossing any cut is
$P(c^+(X)+c^-(X))=2Pc^+(X)$, so every source cut doubles. A Gomory--Hu tree~\cite[Theorem 1.1]{pfGH}
therefore tests every GPU against $2K$ and supplies a violating cut on
failure. For isolated sites, multiply the weights by $n+1$, add a unit
edge from $r$ to every site, then divide the cut values back and round down.

\begin{pfcode}{alg:agvalue}{\pfcall{GatherTime}$(G,\Dvec)$ \quad Recover the time and a matching cut}
\pfstep{$L\gets0$, $U\gets D$, $C\gets\sum_e c_e$. Choose $X\gets\{v\}$ with $D_v>0$.}
\pfstep{\textbf{while} $U-L\ge C^{-2}$ \textbf{do}}
\pfstep[1]{$P/Q\gets(L+U)/2$. Test the scaled source cuts using a Gomory--Hu tree.}
\pfstep[1]{\textbf{if} the test passes \textbf{then} $U\gets P/Q$.}
\pfstep[1]{\textbf{else} $L\gets P/Q$ and $X\gets$ the source side of a failing cut with $r$ removed.}
\pfstep{\textbf{return} $(D(X)/c^+(X),X)$.}
\end{pfcode}

Every relevant cut has positive integer egress, so $D$ is feasible.
The remembered ratio and the optimum lie in $(L,U]$ and have denominators
at most $C$. Distinct such ratios differ by at least $C^{-2}$. This proves
exact recovery in $O(\log m)$ tests with polynomial integer weights.
Fix $P/Q$ at the reduced optimum from now on.

\subsection{Eliminating switches in batches}\label{pf:ag-splits}

Maintain a family of tight bipartitions with witnesses as in
Section~\ref{pf:splitting}. The family is compatible, meaning that
orienting its sides away from any one vertex makes them laminar.
For switch $w$ use the sides avoiding $w$. A pair $u\to w\to v$ is
allowed if no maximal side contains both $u$ and $v$.
A full split takes the smaller of the two remaining capacities.

\begin{pfcode}{alg:agsplit}{\pfcall{SplitSwitches}$(Pc,Q\Dvec)$ \quad Preserve the source-cut test}
\pfstep{$\mathcal L\gets\varnothing$.}
\pfstep{\textbf{for each} switch $w$ \textbf{do}}
\pfstep[1]{Orient $\mathcal L$ away from $w$.}
\pfstep[1]{\textbf{while} $w$ has an entering arc \textbf{do}}
\pfstep[2]{On a temporary graph, make full allowed splits at $w$ until no pair remains.}
\pfstep[2]{Commit the longest feasible prefix by binary search using the source-cut test.}
\pfstep[2]{\textbf{if} all proposed splits were committed \textbf{then break}.}
\pfstep[2]{On the first rejected pair commit its largest feasible integer amount by bisection.}
\pfstep[2]{$X\gets$ a side exposed by testing one more unit, oriented away from $w$.}
\pfstep[2]{\textbf{for each} maximal side $Y$ crossing $X$ \textbf{do}}
\pfstep[3]{Replace $X$ by the tight union $X\cup Y$ or tight difference $X\setminus Y$ from uncrossing.}
\pfstep[2]{Add the bipartition of $X$ and its witness to $\mathcal L$.}
\pfstep{\textbf{return} the graph on GPUs and $r$, aggregating arcs by ordered pair.}
\end{pfcode}

Splits only decrease cut capacities, so prefix feasibility is monotone.
All protected sides stay tight. A fully accepted list exhausts $w$, since
otherwise the admissible-pair argument of Section~\ref{pf:splitting} gives
another allowed split. On a rejection, the extra unit exposes a side
that was tight just before that unit and contains both endpoints.
In uncrossing it with $Y$, a difference cannot remove either endpoint.
An endpoint in $X\cap Y$ has a link to $w$ outside the union, ruling
out differences by strictness.

The maximal sides are disjoint, so processing one preserves the earlier
decisions. The final $X$ contains both endpoints and cannot be contained
in a maximal side. It is compatible with the whole family and newly forbids
this pair. Orienting away from a fixed vertex bounds the number of additions
by $2n$. Every batch therefore exhausts a switch or adds a bipartition.

Represent the family by marked edges of an inclusion tree with vertex
leaves. Reroot at $w$ and bucket exits by the first marked subtree on
their paths. For a given entrance only its own marked bucket is forbidden.
A list of nonempty buckets suffices. Uncovered exits are always allowed.
To insert $X$, group the included maximal subtrees and uncovered leaves
under a new edge. This takes linear work per batch. Only a partial split
can increase the arc count, by at most one. Thus $O(N)$ batches of
$O(\log m)$ cut tests each cost $Nm^{1+o(1)}$ in total.

\subsection{Packing the reduced graph, part (b)}\label{pf:ag-pack}

Let $p=O(\min\{m,N^2\})$ be the reduced arc count and
$L=\lceil p/N\rceil$. We use the integral packing method of
Gabow and Manu~\cite[Sections 4--5]{pfGM}. At residual target $k$,
validity means that each nonempty set excluding $r$ has ingress at
least $k$. A protected set has ingress exactly $k$. A compatible
out-tree enters each protected set once.

\begin{pfcode}{alg:agpack}{\pfcall{PackTrees}$(G',K,Q)$ \quad Pack from $r$ and return weighted GPU trees}
\pfstep{$k\gets K$, $\mathcal F\gets\varnothing$, output list $\mathcal T\gets\varnothing$.}
\pfstep{\textbf{while} $k>0$ \textbf{do}}
\pfstep[1]{Build the quotient graphs of $\mathcal F$. Copy the residual graph and target to $(H,t)$.}
\pfstep[1]{Start an empty proposal list. \textbf{repeat} up to $L$ times while $t>0$}
\pfstep[2]{Find a compatible tree $T$ on the support of $H$. Stop proposing if the search fails.}
\pfstep[2]{$h\gets\min\{t,\min_{e\in T}c_H(e)\}$. Append $(T,h)$ and set $(H,t)\gets(H-hT,t-h)$.}
\pfstep[1]{Commit the longest valid prefix of proposals by bisection.}
\pfstep[1]{\textbf{if} some proposal was rejected \textbf{then}}
\pfstep[2]{Commit the largest valid integer weight on the first rejected tree $T$, possibly zero.}
\pfstep[2]{$(T,\mathcal F)\gets\pfcall{FastGrow}(G',k,T,\mathcal F)$. Commit $(T,1)$.}
\pfstep[1]{\textbf{else if} the tree search failed and $k>0$ \textbf{then} restart the trial.}
\pfstep{Verify $\mathcal T$. Delete $r$ in every tree and divide all weights by $Q$. \textbf{return} $\mathcal T$.}
\end{pfcode}

Here $G'$ always denotes the committed residual. Committing $(T,h)$
appends it to $\mathcal T$, subtracts $h$ on its arcs
and decreases $k$ by $h$. A set entered $j$ times loses $h(j-1)$ slack.
Thus validity is monotone along the proposal list and in the weight of the
next tree. Rooted mincuts~\cite[Section 2]{pfCut} test both. Rebuilding a
trial graph takes $O(p)$ work since $LN=O(p)$.

\paragraph{Compatible trees.}
Put the protected sets in an inclusion tree with singleton leaves and
the whole graph on top. A quotient has the children of one internal node
as vertices. Assign each arc to the quotient at the lowest common ancestor
of its endpoints, retaining the endpoints. This takes $O(p\log N)$ time.
\begin{pfdiagram}{fig:pfquotients}{One compatible tree and its three quotients.
The head of each entering arc determines the local root. Each chosen arc
is stored in just one quotient.}
\pfpicture{3}
\end{pfdiagram}

Search from the top down as in Figure~\ref{fig:pfquotients}, passing
the root on to its child when there is no entering arc.
In a valid residual with $k>0$ this succeeds.
Indeed the vertices unreachable inside a tight set from a positive
entering head would have ingress below $k$, since they miss that entry
and receive no arc from the reachable part.

\subsection{Repairing a rejected unit}\label{pf:repair}

A supported tree is always removable at $k=1$. At $k\ge2$ a rejected
unit may enter some small cut too many times. The following form of
Gabow--Manu's repair~\cite[Lemmas 4.1--4.2 and Theorem 4.1]{pfGM}
keeps the longest good prefix and protects a new set on each failure.
Write $G'$ for the current residual before removing this unit.

\begin{pfcode}{alg:repair}{\pfcall{FastGrow}$(G',k,T,\mathcal F)$ \quad Repair one tree and update the protected sets}
\pfstep{Order $T$ from $r$ outward, parents before children.}
\pfstep{\textbf{while} $G'-T$ fails the target $k-1$ \textbf{do}}
\pfstep[1]{Bisect to find the first failing prefix $P+xy$ with last arc $xy$. Set $H\gets G'-P$.}
\pfstep[1]{In $H-xy$ send a maximum $r$--$y$ flow. Let $Z$ be the vertices reaching $y$ in its residual graph.}
\pfstep[1]{$Z'\gets Z$ united with all maximal members of $\mathcal F$ crossing $Z$. Add $Z'$ to $\mathcal F$.}
\pfstep[1]{Keep $P$. Regrow to a spanning tree $T$, never entering an already visited protected set from outside.}
\pfstep{\textbf{return} $(T,\mathcal F)$.}
\end{pfcode}

In $H$ every nonempty set avoiding $r$ has ingress at least $k-1$.
Removing $xy$ drops the minimum to $k-2$ and every violated side contains
$y$ and excludes $x$. Reverse residual reachability gives the smallest
such side $Z$~\cite{pfFlow}. It has ingress $k-1$ in $H$, so $P$ has
already visited $Z$.

\paragraph{Why the new set is protected.}
In $H$, each protected set $A$ has ingress $k-1$ if visited and $k$
otherwise. This invariant holds initially by compatibility. For $A$
crossing $Z$, the ingress of $A\cap Z$ is at least the ingress of $A$.
Indeed, if $A$ is unvisited, $P$ removed no arc entering the intersection.
Submodularity forces equality and gives ingress $k-1$ for $A\cup Z$.
Also $x\notin A$. If $x,y\in A$, the intersection would be a smaller
violated side. If $x\in A$ and $y\notin A$, the arc $xy$ would make the
submodular inequality strict. The maximal crossing sets are disjoint,
so their successive unions preserve ingress $k-1$. The result $Z'$ is
laminar with the family, already visited, and entered by $xy$. It must
be new since $xy$ respected all previously protected sets.

\paragraph{Regrowth and cost.}
In a partly visited protected set, its unvisited portion has ingress
at least $k$ in the graph minus the current prefix, whereas the whole
set has ingress $k-1$. Thus some internal arc leads out of the visited
portion. Finish partly visited children first in the quotient hierarchy,
using reachability from $r$ at the top. This takes $\widetilde O(p)$
work by adjacency lists. The retained good prefix never shrinks, so
the invariant continues through each repair. On success all protected
sets are tight at $k-1$. Each obstruction adds a set to a laminar family,
so there are $O(N)$ obstructions overall, each costing $p^{1+o(1)}$.

\subsection{Running time and verification}

Every committed full removal exhausts an arc or finishes. A batch either
commits $L$ such proposals, needs repair, or finishes. Thus
$O(p/L+N)$ batches propose $O(p)$ trees in all, including discarded work.
Ordinary quotient searches take $O(p)$ per proposal and give the bound
$O(Nm^{1+o(1)}+m^2)$.

For the improved bound, initialize the data structure of
Lemma~\ref{pf:report} once per quotient
per batch. During proposals only support deletions matter. The quotients
have $O(N)$ vertices and $p$ arcs in total. Maintenance costs $p^{1+o(1)}$
per batch and reporting costs $Np^{o(1)}$ per tree, for $Nm^{1+o(1)}$ overall.

Allow $O(\log m)$ attempts per quotient even on small graphs, amplify
randomized cut tests, and restart failed or over-budget trials.
Check the matching original cut, every tree, total weight $K$ and the
reduced arc budgets. The source arcs have total capacity $K$, so each tree
uses exactly one and the weight rooted at $v$ is $QD_v$. The shortcut
construction certifies simultaneous physical routability. These checks
ensure correctness on every accepted trial.

\subsection{Reporting trees under deletions}\label{pf:ag-report}

\begin{lemma}\label{pf:report}
For a digraph with $v$ vertices and $e$ arcs put $M=\max(4,v+e)$.
With $M^{1+o(1)}$ total preprocessing and deletion time one can report a spanning out-tree from any specified root, if one exists, in $vM^{o(1)}$ expected time with high probability of success.
\end{lemma}
\begin{proof}
We maintain weights under which each cut in the cyclic part of the
graph has comparable weight in both directions. A fresh sample for each
query then preserves reachability even for adaptive deletions.
Discard loops and keep one live representative per ordered pair.
Only the deletion of the last parallel arc changes the support.
For connectivity and padding, add an undirected dummy star through all vertices with $M$ extra leaves and weight $M^{-6}$ per edge.
In the undirected structures combine opposite arcs, refreshing both together and sampling within the pair by weight.

\paragraph{Balancing the active arcs.} We use the cut updates of~\cite[Section 3]{pfBalance} with a barrier for small slacks.
Initially all arcs are active and $y=0$.
For active $ab$ let
\[
 s=1+y_a-y_b,\qquad w=1/s+1/s^2,\qquad
 \Psi=\sum_{\rm active}\bigl(\log(4M/s)+1/s\bigr).
\]
Store an undirected weight $u$ approximating $w$.
Let $g$ be outgoing minus incoming stored weight on real active arcs, $W$ total undirected cut weight including dummies.
Initially and after each deletion run the following loop using the deterministic min-ratio structure~\cite[Definition 5.2, Theorem 5.4]{pfDyn} with gradient $-g$.
The structure returns an implicit side $X$ and $U\ge W(X)$ with
$g(X)/U\ge\max_{W(S)>0}|g(S)|/(\beta W(S))$, $\beta=M^{o(1)}$.
Set $\theta=1/(16\beta)$. Refreshing a pair recomputes the slacks,
sets aside arcs with $s>2M$ until deleted, and assigns each remaining
arc a weight $u$ within relative error $\theta/100$ of $w$. Reinsert
the undirected weight and adjust $g$ accordingly.

\begin{pfcode}{alg:balance}{\pfcall{Balance} \quad Initialize once, then restore balance after each deletion}
\pfstep{At initialization refresh all pairs. On deletion remove the arc and update its pair and $g$.}
\pfstep{\textbf{while} $g\ne0$ \textbf{do}}
\pfstep[1]{Obtain the implicit cut $X$, its imbalance $g(X)$ and the bound $U$.}
\pfstep[1]{\textbf{if} $g(X)\le\theta U$ \textbf{then break}.}
\pfstep[1]{Choose dyadic $\delta\in[\theta/(64U),\theta/(32U)]$. Shift $y$ by $\delta$ on $X$ implicitly.}
\pfstep[1]{Refresh every pair reported by the potential-change detector at threshold $\theta/100$.}
\end{pfcode}

No arc set aside lies on an active cycle since slacks sum to cycle length.
Thus all surviving cycles stay active.
Between reports $u|\Delta s|<\theta/100$ from the last refresh, where $us\ge0.99$ at refresh.
Hence $|w-u|\le\theta u/10$ and $s\le3M$.
Each crossing change $h=\pm\delta$ has $|h|\le\theta s/25$, hence $0<t=s+h<4M$ and
\[
 \log(t/s)+1/s-1/t\ \ge\ h w s/t\ \ge\ h u-|h|\theta u/5 .
\]
Thus each shift drops $\Psi$ by at least $\delta(g(X)-\theta U/5)\ge\theta^2/128$.
Removing arcs only helps.
Initially $\Psi=O(M\log M)$, bounding both $1/s$ and the number of shifts by $M^{1+o(1)}$.
The detector in the cited structure gives $M^{o(1)}/\theta$ reports amortized per shift and subpolynomial work per operation.
All weights and nonzero step sizes are polynomially bounded in both directions ($U<g(X)/\theta$ on a shift), so a common polynomial grid suffices, scaling weights up and potentials down reciprocally.
Only differences of potentials are needed.

At termination $|g(S)|\le\beta\theta W(S)=W(S)/16$ for every cut.
The dummies weigh less than one real arc, so each direction carries at
least a third of any positive real cut weight $W_0$.
Thus no active arc joins distinct strongly connected components (take a source component in any nontrivial weak component).

\paragraph{Maintaining lists for sampling.}
On these changing undirected weights maintain the deterministic tree cut sparsifier and its explicit layered graph~\cite[Definition 4.2, Theorem 4.4, Lemma 4.5, Remark 4.6]{pfDyn}.
Observe tree, representative and layer edits as performed, rebuilding this second structure every $M$ weight updates.
Total time and edits are $M^{1+o(1)}$.
For each tree edge $f$, its representative reaches leaves including every arc of its fundamental cut, of total weight at most $q=M^{o(1)}$ times that cut's weight.
Split the layered graph into $D'=M^{o(1)}$ forests by fixing incoming slot numbers and choosing one slot per level in all ways (polylogarithmic indegree, $O(\log^{1/6}M\log\log M)$ levels).
Every reachable leaf occurs in one to $D'$ forests.
Maintain descendant masses and weighted child search trees along ancestor chains.
Thus an edit, a mass query, or a proportional draw from the combined lists costs $M^{o(1)}$.

Write $M_f$ for list mass with repetitions.
Every real cut of weight $W_0>0$ extends over the dummies and Steiner vertices to a tree cut with $\sum_{f\ {\rm crossing}}M_f\le A W_0$, $A=2D'q^2$.
Indeed the fundamental graph cut costs at most the tree edge weight and a minimum extension costs at most $qW$.
Let $J=O(\log M)$ bound the number of dyadic mass scales and take
$R=\lceil C A J\log M\rceil$ for a sufficiently large constant $C$.

\begin{pfcode}{alg:report}{\pfcall{ReportTree}$(r)$ \quad Sample a subgraph for one root query}
\pfstep{Expose the tree paths from the original vertices to $r$ in a link--cut tree~\cite{pfST}.}
\pfstep{$S\gets\varnothing$. \textbf{for each} distinct exposed tree edge $f$ with $M_f>0$ \textbf{do}}
\pfstep[1]{Draw $R$ independent samples by mass from the list of $f$. Add real arcs to $S$ with their directions.}
\pfstep{For each head with a live incoming arc set aside by \pfcall{Balance}, add one such arc to $S$.}
\pfstep{Search $S$ from $r$. \textbf{return} the search tree if spanning, and failure otherwise.}
\end{pfcode}

The polylogarithmic hop diameter bounds the total exposed path length by
$\widetilde O(v)$. The query thus takes $vM^{o(1)}$ expected work.

\paragraph{Simultaneous coverage of all cuts.}

Assign each active arc for analysis to a least-mass edge on its tree path.
For a given cut some scale $[t,2t)$ contributes entering weight at least $W_0/(3J)$.
The extension crosses $1\le h\le AW_0/t$ edges of mass at least $t$ in the visited tree.
Their identities and crossing signs determine all entering arcs of this
scale. Indeed all edges on the tree path of such an arc have mass at
least $t$. Summing the signed crossings along the path gives the difference
of the endpoint indicators (Figure~\ref{fig:pfsample}, left).
Thus there are only $M^{O(h)}$ possible such entering sets.
Even drawing only at assigned edges, the miss probability for each is at most
$\exp(-RW_0/(6Jt))\le M^{-Ch/6}$.
Summing over $h$ and scales proves simultaneous coverage with high probability.

\begin{pfdiagram}{fig:pfsample}{Two steps in reporting a tree. Left, the signed crossings of a
tree path telescope. Right, one incoming arc per head suffices among
arcs set aside. The dotted arc may be dropped.}
\pfpicture{4}
\end{pfdiagram}

The sample therefore preserves every strong component.
Line 4 of Algorithm~\ref{alg:report} restores one incoming arc per
affected head as in Figure~\ref{fig:pfsample} (right).
This retains an entrance to each nonsource component, so the condensation DAG keeps the same sources.
A root reaches the whole graph exactly when its component is the unique
source, so the search succeeds whenever such a tree exists and coverage
holds. Fresh draws make this guarantee conditional on the entire history.
\end{proof}

\section{When reduce-then-broadcast is optimal}\label{pf:cases}

\begin{pfstatement}{thm:cases}
On symmetric-duplex networks, reduce-then-broadcast is universally
optimal for a given set of switch types exactly when at most one of
copy-only, merge-only and full occurs. Forward-only switches may be present
or absent. Over all such networks, allowing arbitrary mixtures of types,
\[
 \frac{36}{35}\le
 \sup_G\frac{\Topt{root}}{\Topt{AR}}\le\frac76 .
\]
\end{pfstatement}

A rooted pattern consists of a reduction tree, a path carrying the result,
and a broadcast tree. The two trees need not use the same routes. We first
extract trees without paying for their connection. We then bound the cost
of connecting them and give networks on which this costs extra.

\subsection{Extracting reduction and broadcast trees}\label{pf:traces}

Prune one AllReduce slice, split operations locally into binary merges
and copies, and give each input and output its own leaf wire.
Distinguish all logical wire occurrences, even at the same site. The input--output pairs whose unique path uses wire $e$ form a
rectangle $A_e\times B_e$. Two intersecting rectangles are ordered along
a common path, so their input sides nest and their output sides nest in
reverse order. Call a wire \emph{proper} if neither side is full.

Unless already rooted, each path $P(i,j)$ from input $i$ to output $j$
passes the first copy $c_i$ before the last merge $m_j$. Otherwise some
vertex receives all inputs and reaches all outputs. The wires strictly
between these operations are precisely the proper wires on the path
because copies separate disjoint output sets and merges combine disjoint
input sets. Trace all inputs to $m_j$ for a reduction $R_j$, and $c_i$ to all
outputs for a broadcast $F_i$. Uniqueness makes the traces trees. Their
only common wires form the path $Q_{ij}$ from $c_i$ to $m_j$.

\begin{pfdiagram}{fig:pftraces}{The reduction trace $R_j$ (upper arrow) and broadcast trace $F_i$ (lower arrow)
share the wires of $Q_{ij}$.
The right panel indexes the four shared paths when $k=2$.}
\pfpicture{5}
\end{pfdiagram}

\paragraph{Choosing traces with bounded total load.}
Choose nonempty label sets $X,Y$ minimizing $|X|+|Y|$ subject to every
proper rectangle meeting $X\times Y$ remaining proper upon restriction.
The full sets work. Both sizes are at least two since every pair lies
on a proper wire. For each $i\in X$, some surviving rectangle has input
side $X\setminus\{i\}$, or we could delete $i$. The dual assertion holds
for each $j\in Y$.

If $|X|\ge3$, these input sides intersect pairwise and are incomparable.
Their output sides must be disjoint, giving $|Y|\ge|X|$. Applying the same
reasoning to $Y$ shows $|X|=|Y|=k$. For $k\ge3$ the corresponding output
sides are singletons $\{b_i\}$ defining a bijection. A surviving input side
$A$ of size at least two meets and is incomparable with $X\setminus\{i\}$
for each $i\in A$. Its output side must therefore omit every such $b_i$.
Thus
\begin{equation}\label{pf:trace-load}
 |A_e\cap X|+|B_e\cap Y|\le k \qquad\text{for each proper wire }e .
\end{equation}
The inequality is immediate for singleton or empty sides and for $k=2$.
Consequently the $2k$ traces $F_i$ and $R_j$ use each wire at most $k$
times. Nonproper wires occur in only one family. For a rooted pattern take
its two phases with $k=1$, omitting the connecting path.

\subsection{The universally optimal cases}

With only full and forwarding switches, forget the orientation of each
trace. Every branch may both merge and copy. Reduce toward any GPU and
broadcast back on the same trace. Giving each of the $2k$ patterns weight
$1/(2k)$ charges either direction of a link at most half the sum of the
original two directional loads, by~\eqref{pf:trace-load}. Symmetry makes
this feasible at the same rate. If the only nonforwarding switches are
copy-only, or only merge-only, the independent partition proof in
Appendix~\ref{pf:ar} supplies an optimal packing rooted at GPUs.

\subsection{Upper bound on the loss from requiring a root}\label{pf:root-upper}

For a selected pair $(i,j)$, join $R_j$ to $F_i$ by sending the result
backward on their shared path. Uniform marginals on $X,Y$ ensure expected
forward use at most one per wire. We need expected reverse use at most
$1/6$. Already rooted slices need no change.

\paragraph{At least three selected labels.}
For $k\ge3$, choose uniformly from the bijection $i\mapsto b_i$ and the
dual bijection $j\mapsto a_j$. They share no pair. Indeed every occurrence
of side $X\setminus\{i\}$ has opposite side $\{b_i\}$ by incomparability,
and dually for $Y\setminus\{j\}$. If $(i,j)$ belonged to both bijections,
deleting those two labels would preserve properness, contradicting
minimality. A proper rectangle contains at most one of the $2k$ pairs.
Indeed two inputs exclude the first bijection, two outputs exclude the
second, and on a singleton pair the bijections are disjoint. Each wire is therefore
reversed with probability at most $1/(2k)\le1/6$.

\subsection{Upper bound with two selected labels}\label{pf:square}

Call the four paths $Q_{ij}$ in Figure~\ref{fig:pftraces} cells. Their restricted rectangles have singleton sides, so the cells are
wire-disjoint. Along a path the input sets grow and the output sets shrink.
Thus every input--output path meets their union in at most one interval
in one cell. We construct six rooted patterns with at most six forward
uses and one reverse use of each wire.

\paragraph{Moving the two roots.}
For any labels $x,y$, choose a copy $u$ preceding a merge $v$ on the
shared path of $R_y,F_x$. Orient the reduction toward $v$, the broadcast
away from $u$, and send the result back from $v$ to $u$. This reverses
the suffix, prefix and middle once each. Only the middle is used twice
forward. The displaced roots become relays and all branches retain their
permissions.

If $P(x,y)$ shares no wire with $P(i',j')$, we can choose $u$ where the
path loses the ability to reach $j'$ and $v$ where it first carries $i'$.
The copy comes first since no wire can do both. With these choices a
doubled wire necessarily satisfies
\[
 i'\notin A_e,\qquad j'\notin B_e .
\]

\paragraph{Two patterns rooted at terminals.}
We need vertex-disjoint diagonals $P(t,t),P(s,s)$ meeting different cells.
In each row the two cells separate at the first copy and in each column
they meet at the last merge. Mark the cell where each selected input
diagonal leaves that copy and where each selected output diagonal enters
that merge. For an unmarked $ij$ take diagonals $i,j$. Any intersection
would lie on $P(i,j)$, forcing the first or last wire of that cell to
be marked.

If all cells are marked, the four marks are distinct. Some two diagonals
are disjoint. Otherwise all four would have a common vertex. To see this,
for any three choose one vertex per pairwise intersection. The three
vertices are ordered by reachability. Uniqueness places the middle one
on the path through the extremes. Thus every three paths meet. On one
fixed path the intersections with the others are pairwise intersecting
intervals, so all meet. A common vertex would receive both selected
inputs and serve both selected outputs, impossible since the inputs
first meet for output $j$ at $m_j$, after the outputs separate.

Cut one wire of each diagonal to obtain a pattern rooted at the GPU
common to its leaves. On both arms gather the side sums toward this GPU
and distribute back to the side outputs, stopping at the furthest needed
branch. Off-diagonal trees in this pattern are disjoint by uniqueness.
Each wire is used at most once forward. The reversed portions are the
prefix up to the last merge before the cut and the suffix from the first
copy after it.

Let $P(t,s)$ leave the first diagonal at $a$ and join the second at $b$.
Cut just after $a$ and just before $b$, respectively, projecting to the
nearest wire of the diagonal's cell interval if needed
(Figure~\ref{fig:pfterminals}).

\begin{pfdiagram}{fig:pfterminals}{The two diagonals, with their cell intervals shaded.
Here $a$ lies inside the first interval and $b$ beyond the second. Move
the cut just before $b$ back to the last wire in the second interval.
The slashes mark the final cuts.}
\pfpicture{6}
\end{pfdiagram}

In that interval
denote the end of any nonempty reversed prefix by $M$ and the start of
any nonempty reversed suffix by $C$. They lie strictly before and after
the respective junction. Projection past an endpoint leaves the
corresponding reversed portion empty.

\paragraph{Four patterns from pairs.}
Start with $(i,j)$ in each cell. If $M$ exists, replace $i$ by an input
$x$ from the other arm of $M$. If $C$ exists, replace $j$ by an output
$y$ on the other arm of $C$. The new shared path uses an optional
approach $I$ from $c_x$ to $M$, the unreversed middle of the cell and an
optional exit $O$ from $C$ to $m_y$. By uniqueness $I$ carries no selected
input and serves $j$, while $O$ carries $i$ and serves no selected output.

\begin{pfdiagram}{fig:pfreversals}{A cell with both changes.
The dashed path reverses the middle of the cell and the two side paths.
The solid arrows below show the terminal pattern's reversals.}
\pfpicture{7}
\end{pfdiagram}

\paragraph{Reverse count.}
Figure~\ref{fig:pfreversals} shows disjointness inside a cell. With one or
two changes absent, the corresponding side paths and terminal reversals vanish.
Outside the cells the two diagonals are disjoint. The $I$ paths lie on
separate branches of the in-tree for $s$, joining the first diagonal
before $a$ and the second before $b$. A further intersection with either
diagonal would give a second path to $s$ or a cycle. Dually the $O$ paths
branch in the out-tree from $t$ after divergence at $a$. The label sets
preclude a common wire of $I$ and $O$.

\paragraph{Forward count.}
Write bars for opposite labels. To choose the moving roots in each pair,
use the following disjoint paths.
\begin{itemize}
\item With $M$ present, avoid $P(i,\bar j)$. Any common wire would lie
on $P(i,y)$ and either bring $x$ to the diagonal wire just before $M$
or let it reach $\bar j$. Both are impossible. Only $I$ can be doubled.
\item With only $C$ present, dually avoid $P(\bar i,j)$. Only $O$ can be doubled.
\item In an unchanged cell avoid the path of the opposite cell's
\emph{final} pair. It contains a wire of that opposite cell. An intersection
would bring $i$ there or let that wire reach $j$.
\end{itemize}
A doubled cell wire is therefore missed by the opposite pair. A doubled
wire outside the cells originally had two forward uses by its unique
selected label. Each of at most two changed pairs adds at most one use,
since a doubling pair already used it. Thus the four pairs contribute
at most four forward uses. Including the two terminal patterns proves
the counts.

In both cases, averaging the replacements turns directional
loads $L$ into loads at most $L_{uv}+L_{vu}/6$ on $uv$. Symmetry makes
them feasible after stretching time by $7/6$.

\subsection{Lower bound and failure with both one-sided types}\label{pf:root-lower}

\paragraph{Pricing a rooted pattern.}
Use symmetric lengths $l$ and potentials $p$ vanishing on GPUs, with $|p(u)-p(v)|\le l_{uv}$.
Price $uv$ at $l_{uv}+p(v)-p(u)$.
In a rooted pattern suppress the last merge and first copy.
Telescoping leaves the lengths of the two unrooted binary trees plus $\sigma p$ at each branch ($\sigma=+1$ for reduction, $-1$ for broadcast), and the nonnegative connecting length.
Each signed tree cost is itself a sum of nonnegative prices by orienting at a GPU leaf.
In both constructions, run the stated patterns in one unit of time,
giving each link capacity equal to the larger of its two directional loads.
If the resulting directed price budget is $B$ and every rooted pattern
costs at least $c$, then the rooted rate is at most $B/c$.
The ratio of the exhibited rate to this upper bound is a lower bound on
$\Topt{root}/\Topt{AR}$, since rates are $D/T$.

\paragraph{Three GPUs.}
Figures~\ref{fig:pfthree} and~\ref{fig:pfpatterns} specify the network
and a schedule of rate $12$ per permutation.
Use all six permutations of $0,1,2$. Over these permutations one copy
of $P$ per permutation has net traffic two on each
$C_i\to Q\to E_i$, zero elsewhere.

\begin{pfdiagram}{fig:pfthree}{Three-GPU network. Take the union over ordered $i\ne j$ in $\{0,1,2\}$.
Equal labels denote the same vertex and repeated links count once.
A superscript gives the potential $p$ (default zero).}
\pfpicture{8}
\end{pfdiagram}

\begin{pfdiagram}{fig:pfpatterns}{One permutation of the three-GPU schedule. The left margin gives the multiplicity.
Read each row from inputs to outputs. Equal labels here denote separate visits to one site.}
\pfpicture{9}
\end{pfdiagram}

Only $C_i\to U_i,V_i\to E_i$ have net load ($12$ each), with free reverse directions.
Thus rate $72$ costs the entire budget $6(4\cdot22+8\cdot24)=1680$.
For distinct $i,j,k$ use the following distance lower bounds, each changing by at most the length of any link.
\[
\begin{array}{c|ccccc}
 &i&ij&E_i,C_i&Q&U_i,V_i\\\hline
 (d_i,d_j,d_k)&(0,6,6)&(2,4,6)&(3,5,5)&(4,4,4)&(2,4,4)
\end{array}
\]
At the unique branch of each signed tree, $d_i+d_j+d_k+\sigma p\ge12$ by its permissions.
Hence the rooted rate is at most $1680/24=70$, giving $36/35$.
To remove all full switches, apply Figure~\ref{fig:pfsplitfull} at
each such site. This preserves the exhibited rate, and contraction
maps every rooted solution back to a rooted solution.

\begin{pfdiagram}{fig:pfsplitfull}{Replacing a full site. The link of capacity $M$ carries the value
to the copier and the copies back. Choose $M$ larger than all this traffic.}
\pfpicture{10}
\end{pfdiagram}

\subsection{Failure with full switches and a single one-sided type}
Use the inner network and gate layers in
Figures~\ref{fig:pfnine} and~\ref{fig:pflayers}.
There are six patterns per layer. Use the six permutations of $P$ from
Figure~\ref{fig:pfpatterns} on the row ports, and the patterns of
Figure~\ref{fig:pfinner} on the other two layers.
Each active gate reduces its three inputs and broadcasts back the result.

\begin{pfdiagram}{fig:pfnine}{Inner network for nine GPUs, with the conventions of Figure~\ref{fig:pfthree}.
Take the union over ordered $i\ne j$ in $\{0,1,2\}$. The ports and $E_i$ are now full switches.}
\pfpicture{11}
\end{pfdiagram}

\begin{pfdiagram}{fig:pflayers}{The three layers use the same GPUs $x_{ij}$. Each of the nine full gates
has three GPU links labeled \pflengthcap{240}{6}. Its fourth link goes to the indicated port in Figure~\ref{fig:pfnine}.}
\pfpicture{12}
\end{pfdiagram}

\begin{pfdiagram}{fig:pfinner}{The two other inner patterns. In the column layer $\{\rho,\bar\rho\}=\{r,s\}$,
with three copies for each root $\rho$. In the last layer use each ordered pair $i\ne j$ once.}
\pfpicture{13}
\end{pfdiagram}

In each pattern of a layer, its GPU and gate links carry one each way.
The only net loads are two on $C_i\to U,V\to E_i$, with free reverse directions.
For $K=9\cdot240+210=2370$ the three internal prices are $22,90,36$.
Thus the budget is $\sum 6(2K-2I+\text{internal price})=18(2K)-12$.

\paragraph{Cost of a signed tree.}
Each signed tree costs at least $K$.
A cheaper one uses exactly nine GPU links and at most three gate exits, since $10(240-1/2)>K$ and $9(240-1/2)+4(55-1/2)>K$.
Thus GPUs are leaves and the three gates cover disjoint groups, forcing one layer since groups in different layers intersect.
Each gate joins three GPU spokes to its one exit by two binary branches, contributing $-3\sigma$ in total for columns and zero otherwise.
It remains to bound the three-arm cost at the ports.
For rows extend the distance table by $(5,5,5)$ at $U$ and $(8,8,8)$ at the other new inner sites.
For columns the sum of distances plus $\sigma p$ is at least $48$ for merging and $42$ for copying, by inspection at $U,V,h,r,s$ and distance at least $17$ per arm elsewhere.
For the last layer $d(h,Q)=18$ and the extra arm from $h$ covers $|p|$.
Thus each inner cost including the gate correction is at least $I$, so the rooted rate is at most $18-1/395$.

Reversing wires and exchanging permissions gives the full and merge-only example.
Any desired additional type can be attached as a leaf of a GPU, which can simulate it.

\subsection{The four-GPU example}

For Examples~\ref{ex:capnet} and~\ref{ex:mcg}, run the MCG of
Example~\ref{ex:mcg} twice, routing the two outputs of $x$ separately
through $a$ and those of $y$ through $b$. Add one copy of each row of
Figure~\ref{fig:pffour}.

\begin{pfdiagram}{fig:pffour}{Six rooted patterns, one per row. Each circle gives a GPU.
The center GPU supplies its own input and takes its own output locally.
Small letters along arrows are intermediate visits, read from left to right.}
\pfpicture{14}
\end{pfdiagram}

Counting hops saturates every arc except $ax,ac,bd,by$ (load two) and $ez,fz$ (zero).
The outgoing capacity at GPU $0$ bounds the rate by eight.

\begin{pfdiagram}{fig:pffourprice}{Directed prices on the network of Example~\ref{ex:capnet}.
Every unmarked direction has price zero.}
\pfpicture{15}
\end{pfdiagram}

\paragraph{Checking the price bound.}
For shortest distances $d$ at the prices of Figure~\ref{fig:pffourprice}, set $R_{\{i\}}(v)=d(i,v)$ and split at the last merge to obtain
\[
 R_S(v)=\min_{u\in\Vm,\ \emptyset\ne A\subsetneq S}
 \bigl(R_A(u)+R_{S\setminus A}(u)+d(u,v)\bigr).
\]
Reverse prices and use $\Vc$ for broadcast.
For roots at GPUs, $a,b$, $e,f$, $c,d$, $x,y$, $z$, reduction costs $(27,30,24,26,28,24)$ and broadcast costs $(27,26,30,28,26,36)$, respectively.
Thus the budget $428$ permits rooted rate at most $428/54=8-2/27$.

\section{AllReduce without full switches}\label{pf:ar}

\begin{pfstatement}{thm:ar}
Let $G$ be symmetric-duplex with no full switches. Assume either that at most one
of the copy-only and merge-only types occurs, or that every switch of either
type is adjacent only to GPUs. Then
\[
 \Topt{AR}=\frac D\Phi,\qquad
 \Phi=\min_{\substack{\Pi\text{ partition of }\VG\\|\Pi|\ge2}}
       \frac{\sum_{A\in\Pi}\cut(A)}{2(|\Pi|-1)},\qquad
 \cut(A)=\min_{X\cap\VG=A}c^+(X).
\]
Reduction and reverse broadcast on a packing of routed GPU spanning trees
attain this time with switches only forwarding. For integer capacities
bounded by $N^{O(1)}$,
\begin{enumerate}[label=(\alph*)]
\item the optimal time can be computed in $Nm^{1+o(1)}$ time,
\item an optimal schedule of $m^{1+o(1)}$ weighted trees with explicit
routes can be computed in $m^{3+o(1)}$ expected real arithmetic operations.
\end{enumerate}
\end{pfstatement}

Write $b_e=c_{uv}=c_{vu}$ for the capacity of one direction of an undirected
link $e=\{u,v\}$, and $b(\delta X)$ for the capacity of its undirected cut.
The first two parts of the proof identify the rate $D/\Topt{AR}$.
The algorithms then compute the rate and recover an attaining packing.

\subsection{Upper bound on the rate}\label{pf:ar-upper}

Fix a partition $\Pi$ into $k\ge2$ parts. For each part $A$, choose a
minimum-cardinality minimizer $X_A$ for $\cut(A)$. The $X_A$ are disjoint.
Indeed,
\[
 b(\delta X)+b(\delta Y)\ge
 b(\delta(X\setminus Y))+b(\delta(Y\setminus X)).
\]
For two minimizing sides the differences preserve their GPU sets.
Thus an overlap would give smaller minimizers.

Give the sites of $X_A$ label $A$. Divide the remaining switches into
$P$, where merging is forbidden, and $S$, where copying is forbidden,
with no link between $P$ and $S$. If one type is absent, use just one class.
Otherwise put precisely the remaining merge-only switches in $S$.
Their adjacency restriction gives the required separation.

\begin{pfdiagram}{fig:pfcharge}{Charged directions for a partition.
Each $X_A$ is a minimum physical side. The two unlabeled classes have no
link between them. Only the displayed directions count toward the budget.}
\pfpicture{16}
\end{pfdiagram}

Charge the directions in Figure~\ref{fig:pfcharge} for all parts.
The total charged capacity is $\sum_A\cut(A)$. A link between labeled sets contributes both directions
and a link from a labeled set to the remainder contributes one.

Prune a slice to its useful wires and subdivide routes into hops. At each
occurrence in $P$ inherit the unique predecessor's label, and in $S$ the
unique successor's label. The DAG and the absence of $P$--$S$ links make
these assignments well defined. Every change of label is charged.

\paragraph{Counting changes.}
Order hops topologically. Every label has a first departure to a different
label, since its inputs must reach all outputs. Let $A$ be the last label
to make its first departure. At least $k-1$ changes have already occurred.
From that departure onward, paths from an input in $A$ must enter each
other label, requiring at least $k-1$ more changes. Hence
\[
 2(k-1)D\le T\sum_{A\in\Pi}\cut(A).
\]
Minimizing the rate bound over $\Pi$ gives $D/T\le\Phi$.

\subsection{Nonconstructive proof of achievability}\label{pf:ar-existence}

A routed GPU tree $T$ uses link $e$ with multiplicity $a_e(T)$.
Reduction to any GPU and broadcast back use $a_e(T)$ traversals in
\emph{each} direction. By packing LP duality, it suffices to prove for all
undirected lengths $\ell\ge0$ that
\begin{equation}\label{pf:ar-mst}
 \Phi\,W(\ell)\le b\cdot\ell,\qquad
 W(\ell)=\min_T a(T)\cdot\ell .
\end{equation}
Indeed, the dual of maximizing $\sum_T r_T$ under $\sum_T a(T)r_T\le b$,
$r_T\ge0$, minimizes $b\cdot\ell$ subject to $W(\ell)\ge1$.

\paragraph{A cheapest tree.}
Use the shortest-path forest of Mehlhorn~\cite{pfMehlhorn}.
Let $r(v)$ be a nearest GPU at distance $d_v$, with each GPU its own
root. For every link $uv$ with distinct roots, use the candidate edge
$r(u)r(v)$ of Figure~\ref{fig:pfmst}.

\begin{pfdiagram}{fig:pfmst}{A candidate GPU edge and the contribution of its physical link $uv$ to
the sum of cuts at threshold $t$. The shaded area is at most $2\ell_{uv}$.}
\pfpicture{17}
\end{pfdiagram}

These candidates preserve the lightest edge across every GPU bipartition.
For a shortest path between opposite GPUs, some link has opposite roots,
and its candidate costs at most the path length. Conversely every candidate
is realized by a route. The cut property of minimum spanning trees (MSTs)
therefore gives candidate MST weight $W(\ell)$.

\paragraph{Integrating the cut bound.}
At threshold $t$ let $k(t)$ be the number of GPU components formed by
candidates of length at most $t$. For each component $A$ take
$X_A(t)=\{v:r(v)\in A,\ 2d_v\le t\}$. These disjoint sides have total
cut at least $2\Phi(k(t)-1)$. Suppose $d_u\le d_v$. The endpoints enter
at $2d_u$ and $2d_v$, and their roots are connected by $L_{uv}\ge2d_v$
by the triangle inequality. Integrating the multiplicity bound in
Figure~\ref{fig:pfmst} gives at most
\[
 2(d_v-d_u)+2(L_{uv}-2d_v)=2\ell_{uv}.
\]
Kruskal's algorithm gives $W(\ell)=\int_0^\infty(k(t)-1)\,dt$, since
$k(t)-1$ is the number of MST edges longer than $t$. Integrating the two
bounds proves~\eqref{pf:ar-mst}. The packing attains rate $\Phi$.

\subsection{Algorithm for the optimal value, part (a)}\label{pf:ar-value}

For $p\ge0$, include the one-part partition in
\[
 F(p)=\min_\Pi\sum_{A\in\Pi}(\cut(A)-p).
\]
Its contribution is $-p$, so $p\le2\Phi$ exactly when $F(p)=-p$.
Write $z(A)=\sum_{i\in A}z_i$ and $a^+=\max(a,0)$.
The left panel of Figure~\ref{fig:pfmincuts} implements one coordinate
update. The right panel gives the related shard test in Appendix~\ref{pf:variable}.

\begin{pfdiagram}{fig:pfmincuts}{Auxiliary arcs for the two cut tests, shown for one GPU $j\ne i$.
Physical arcs remain in $G$. The source $i$ also has its own arc to the sink $t$ or $z$.}
\pfpicture{18}
\end{pfdiagram}

\begin{pfcode}{alg:threshold}{\pfcall{Threshold}$(b,p)$ \quad Test $p\le2\Phi$ and return a minimizing partition}
\pfstep{$z_i\gets-p$ for every GPU $i$.}
\pfstep{\textbf{for each} GPU $i$ \textbf{do}}
\pfstep[1]{Make a fresh copy of the duplex graph with source $i$ and new sink $t$.}
\pfstep[1]{For every GPU $j$ add $i\to j$ of capacity $z_j^+$ and $j\to t$ of capacity $(-z_j)^+$, omitting loops.}
\pfstep[1]{$(q,X)\gets$ minimum $i$--$t$ cut value and source side. Set $A_i\gets X\cap\VG$.}
\pfstep[1]{$z_i\gets z_i+q-\sum_j z_j^+-p$.}
\pfstep{$\Pi\gets$ unions of the connected components of the overlap graph of the sets $A_i$.}
\pfstep{\textbf{return} $(z(\VG)=-p,\ \Pi)$.}
\end{pfcode}

Initially $z(A)\le\cut(A)-p$ for every nonempty $A$.
A source side with GPU set $A\ni i$ has minimum cost
$\cut(A)+\sum_j z_j^+-z(A)$. Thus each increase is the largest possible
while preserving all inequalities. It makes $A_i$ tight, and previously
tight sets stay tight. The function $\cut$ is submodular by intersecting
and uniting physical minimizers. Consequently intersecting tight sets
have tight union. Merging the $A_i$ along overlaps produces a tight
partition, so $z(\VG)$ attains the lower bound it gives for $F(p)$.

\begin{pfcode}{alg:arvalue}{\pfcall{ReduceTime}$(b,D)$ \quad Recover the exact rate and completion time}
\pfstep{$L\gets0$, $U\gets2\sum_e b_e$.}
\pfstep{\textbf{while} $U-L\ge (N-1)^{-2}$ \textbf{do}}
\pfstep[1]{$p\gets(L+U)/2$. Call $(\mathrm{ok},\Pi)\gets\pfcall{Threshold}(b,p)$.}
\pfstep[1]{\textbf{if} $\mathrm{ok}$ \textbf{then} $L\gets p$ \textbf{else} $U\gets p$.}
\pfstep{\textbf{for} $j=1,\ldots,N-1$ \textbf{do}}
\pfstep[1]{\textbf{if} $\lceil jL\rceil\le jU$ \textbf{then} set $\Phi\gets\lceil jL\rceil/(2j)$ and \textbf{return} $(\Phi,D/\Phi)$.}
\end{pfcode}

The interval always contains $2\Phi$. Its reduced denominator is at most
$N-1$, so at the final width only one such fraction can occur.
Each of $O(\log m)$ calls to Algorithm~\ref{alg:threshold} uses $N$
mincuts and $O(N^2)$ other work, merging sets by their common GPUs.
Scaling by the trial denominator keeps the capacities polynomially
bounded. The deterministic flow algorithm~\cite{pfFlow} gives the
stated time.

\subsection{Algorithm for the optimal schedule, part (b)}\label{pf:ar-pack}

Given the rate from Algorithm~\ref{alg:arvalue}, we now construct the
schedule. The optimum may saturate several cuts simultaneously. To recover exact
weights, we reserve a small positive amount on a well-conditioned spanning
list of columns, approximate the remainder, and absorb the error into the
reserve.

\subsubsection{The packing cone and the face test}

Index the undirected links by $1,\ldots,d-1$. Use one column
$v=(a(T),1)$ per tree with simple routes and slack columns $(\mathbf e_i,0)$
for unused capacities. Write $g(v)=v/\|v\|_1$.
By the preceding proof their cone consists of nonnegative $(b,t)$ satisfying
\begin{equation}\label{pf:ar-rows}
 h\cdot(b,t)=\sum_{A\in\Pi} b(\delta X_A)-2(|\Pi|-1)t\ge0
 \qquad(X_A\cap\VG=A)
\end{equation}
for all partitions and choices of sides. This also holds at zero capacities
by closedness of the finitely generated cone.

Let $q$ be the denominator of $\Phi$, $x=q(b,\Phi)$ and $\mathcal F$ the
smallest face containing $x$. Choose $P=(2+m+\|x\|_1)^C$ for a sufficiently
large constant $C$, bounding $d$, all row and column one-norms and the
polynomial list sizes below. Every row slack at $x$ is integral.

The test $\pfcall{Admit}(v)$ checks whether $x-v/(2P^2)$ is in the cone.
Only a row tight at $x$ can fail, so the test accepts exactly the columns
in $\mathcal F$. Check coordinates first, then run
$\pfcall{Threshold}(b',2t')$ on the trial vector $(b',t')$.
On failure use the negative coordinate or find minimizing physical sides
for the returned partition by ordinary cuts, obtaining a violated row $h$.
The cost is $m^{2+o(1)}$. Maintain a shared sum $H$ of all such rows,
initially zero, and add $h$ on every failure.

\subsubsection{Pricing and reserving columns}

For a direction $u$ we need a nearly best normalized column among those
annihilating $H$. The following procedure uses the MST construction from
Section~\ref{pf:ar-existence}. It stores the forest and the chosen links with
each tree. To obtain $a(T)$, charge every chosen link once and accumulate
the counts of its endpoints up the forest by subtree sums.

\begin{pfcode}{alg:price}{\pfcall{Price}$(u,\delta)$ \quad Maximize $u\cdot g(v)$ to additive error $\delta\le1/4$ under $H\cdot v=0$}
\pfstep{$c\gets u-P(2\|u\|_\infty+3)H$. Choose $i\in\arg\max_{j<d} c_j$.}
\pfstep{$v\gets(\mathbf e_i,0)$, $L\gets c_i$, $U\gets\max_{j\le d}c_j$.}
\pfstep{\textbf{while} $U-L>\delta$ \textbf{do}}
\pfstep[1]{$\theta\gets(L+U)/2$. Set $\ell_j\gets\theta-c_j$ for $j<d$.}
\pfstep[1]{$T\gets$ a cheapest routed GPU tree at lengths $\ell$.}
\pfstep[1]{\textbf{if} $a(T)\cdot\ell<c_d-\theta$ \textbf{then} $L\gets\theta$ and $v\gets(a(T),1)$.}
\pfstep[1]{\textbf{else} $U\gets\theta$.}
\pfstep{\textbf{return} $v$.}
\end{pfcode}

Every excluded column has $H\cdot g(v)\ge1/P$, so the penalty rules it out.
The initial interval bounds the best score for $c$ because $g(v)$ sums to
one. Each trial has nonnegative lengths, and the test is precisely whether
a tree beats $\theta$. Pricing takes $\widetilde O(m)$ work for the polynomial
magnitudes and inverse-polynomial accuracies used here. If a returned column
fails $\pfcall{Admit}$, retry with the updated $H$. Each failure adds an
independent row, since the rejected column annihilates every previous row
but violates the new equality. There are at most $d$ failures in total.

\begin{pfcode}{alg:reserve}{\pfcall{Reserve}$(x)$ \quad Select columns spanning the minimal face}
\pfstep{$\eta\gets P^{-5}$, $B\gets I/\eta$, $A\gets$ empty column list.}
\pfstep{\textbf{repeat}}
\pfstep[1]{\textbf{for each} signed row $u$ of $B$ (both signs) \textbf{do}}
\pfstep[2]{$v\gets\pfcall{Price}(u,1/4)$.}
\pfstep[2]{\textbf{if} $u\cdot g(v)\le1$ \textbf{then continue} to the next row.}
\pfstep[2]{\textbf{if} $\pfcall{Admit}(v)$ fails \textbf{then} retry this row with the new $H$.}
\pfstep[2]{Append $v$ to $A$. Set $y\gets Bg(v)$ and $B\gets(I+yy^\top)^{-1/2}B$. Restart the scan.}
\pfstep[1]{\textbf{if} a complete scan appends nothing \textbf{then return} $A$.}
\end{pfcode}

For $M=\eta^2 I+\sum_{v\in A}g(v)g(v)^\top$ the invariant is $B^\top B=M^{-1}$.
The update costs $O(d^2)$ since it only rescales the direction $y$.
Each append multiplies $\det M$ by $1+\|y\|_2^2>2$. After $s$ appends,
\[
 2^s\eta^{2d}\le\det M\le(\operatorname{tr} M/d)^d
 \le(\eta^2+s/d)^d,
\]
so $s=O(d\log P)$. At termination every face column satisfies
$\|Bg(v)\|_2\le2\sqrt d$ by the final scan.

For any unit $u\in\operatorname{span}\mathcal F$, both $x\pm u/P$ lie in
$\mathcal F$ by integral slacks. One has absolute inner product with $u$
at least $1/P$. Its decomposition into normalized face columns has total
weight at most $2P$, so some $g=g(v)$ satisfies $|u^\top g|\ge1/(2P^2)$.
Cauchy--Schwarz gives
\[
 (u^\top g)^2\le (u^\top Mu)\,\|Bg\|_2^2,\qquad
 u^\top Mu\ge 1/(16dP^4).
\]
Subtracting $\eta^2 I$ and unnormalizing the columns shows that $A$ spans
$\operatorname{span}\mathcal F$ with least positive singular value at least
$\eta$. Reserving $\mu=P^{-6}$ per column leaves $x'=x-\mu A\mathbf1$
in $\mathcal F$, again by integral slacks.

\subsubsection{Approximation and exact correction}\label{pf:ar-cuts}

We use the cutting-plane method of~\cite[Theorem 4.1 and Appendix A]{pfCP}.
In dimension $j$ and a box of radius $R$, it takes $O(j\log(jR/r))$
oracle steps with $\widetilde O(j^2)$ amortized overhead each to find a
feasible point or leave a region containing no ball of radius $r$.
The volume bound applies to adaptive central cuts. The final region has
$O(j)$ retained constraints, each a box constraint or a weakened cut.
Thus it contains the intersection of the original box with the surviving
central halfspaces. We use this fact again for Scan.

\begin{pfcode}{alg:packing}{\pfcall{Pack}$(b,\Phi)$ \quad Compute exact tree rates and routes}
\pfstep{$H\gets0$, $A\gets\pfcall{Reserve}(x)$, $x'\gets x-\mu A\mathbf1$, $z\gets x'/\|x'\|_1$, $\epsilon\gets P^{-20}$.}
\pfstep{Run cutting planes on $[-1,1]^d$ to radius $\epsilon/10$. At each in-box query $y$ do the following.}
\pfstep[1]{Repeat $v\gets\pfcall{Price}(-y,\epsilon/4)$ until $\pfcall{Admit}(v)$ succeeds.}
\pfstep[1]{If $g(v)=z$, keep just $v$ and stop this search. Otherwise cut by $(g(v)-z)\cdot y\ge\epsilon$.}
\pfstep{Keep the columns $v_1,\ldots,v_j$ of the surviving non-box cuts, or the exact match above.}
\pfstep{Find $w\in[0,2]^j$ with $\|\sum_i w_i g(v_i)-z\|_\infty\le10\epsilon$ by cutting planes to radius $\epsilon/(4j)$.}
\pfstep{Round $w_i\|x'\|_1/\|v_i\|_1$ down to a multiple $a_i$ of $\epsilon$ for each $i$.}
\pfstep{Solve $A\Delta=x'-\sum_i a_i v_i$ for the minimum-norm $\Delta$.}
\pfstep{Combine the weights $\mu\mathbf1+\Delta$ on $A$ and $a_i$ on $v_i$. Check nonnegative weights and weighted column sum $x$.}
\pfstep{\textbf{return} the positive tree weights divided by $q$, with their routes expanded. Discard slack columns.}
\end{pfcode}

Since $z$ is a convex combination of normalized face columns, the priced
column satisfies $(g(v)-z)\cdot y\le\epsilon/4$. Thus every returned cut
is violated. The surviving convex hull must come within $4\epsilon$ of $z$.
Otherwise a separating unit normal $u$ with $(g(v_i)-z)\cdot u>4\epsilon$
would center a surviving radius-$\epsilon/10$ ball at $u/2$, since
$\|g(v_i)-z\|_2\le2$. The second search contains its required ball. To see this,
raise the approximating convex weights by $\epsilon/(2j)$ each.
The residual lies in $\operatorname{span}\mathcal F$ and has norm at most
\[
 10\sqrt d\,P\epsilon+jP\epsilon<\mu\eta .
\]
Consequently $\|\Delta\|_2<\mu$, so the correction preserves nonnegativity
and gives the exact packing. Multiply the rates by $D/\Phi$ for volumes.

\paragraph{Work.}
The scans use $\widetilde O(m^2)$ prices. Only appends, failed tests and
the first cutting-plane search need face tests, $\widetilde O(m)$ in all.
Both cutting-plane runs and the dense linear solves take
$\widetilde O(m^3)$ additional work. Expanding $\widetilde O(m)$ trees
takes at most $O(Nn)$ per tree. Verify the packing identity and signs,
restarting failed or over-budget trials. The expected total is
$m^{3+o(1)}$ real arithmetic operations.

\section{AllReduce with full switches}\label{pf:full}

\begin{pfstatement}{thm:full}
Let $G$ be symmetric-duplex and let every merge-only or copy-only switch
be adjacent only to GPUs. Then $\Topt{AR}$ is the least $T$ admitting
weighted trees of total weight $D$ connecting the GPUs, branching only at
GPUs or full switches, and routed on undirected paths. The load on each
link $e$, counting every traversal, must be at most $Tc_e$. Reduction and
reverse broadcast on these trees attain the optimum.

If every switch is full, the problem is fractional Steiner tree packing.
On any class of pairs $(G,\VG)$, computing the time for positive rational
capacities and finding a cheapest Steiner tree for nonnegative rational
costs are polynomial-time equivalent. Both are NP-hard in general and
polynomial-time solvable for a constant number of GPUs, logarithmically
many switches, logarithmic treewidth (including the hierarchy below),
planar graphs with GPUs on a constant number of faces, or graphs with
no $K_4$ minor rooted at four GPUs.
\end{pfstatement}

\subsection{Upper bound on the rate}

Fix nonnegative undirected link lengths $\ell$. Write $W$ for the cheapest
allowed routed tree length and $b_e$ for the capacity in either direction
of link $e$. We show that every feasible rate $P$ satisfies
\begin{equation}\label{pf:full-price}
                    P W\le b\cdot\ell .
\end{equation}
For a one-sided switch $v$ let $d_v$ be its shortest incident length.
Set $p(v)=d_v$ for merge-only switches, $p(v)=-d_v$ for copy-only switches
and $p(v)=0$ elsewhere. Charge hop $uv$ the price
$\ell_{uv}+p(v)-p(u)$. These prices are nonnegative by the adjacency
assumption. The total price budget per unit time is $2b\cdot\ell$.

\paragraph{Eliminating one-sided branches.}
Consider one of the $2k$ traces from Section~\ref{pf:traces}. Expand its
routes, forget orientations, and identify coincident GPUs and full sites.
At a one-sided switch group connected local operations, keeping separate
visits distinct. If a group has $q$ incident spokes of lengths
$\ell_1,\ldots,\ell_q$, at most one is priced at $\ell_i-d_v$.
Indeed a merge group has at most one exit and a copy group at most one
entrance. All other spokes cost $\ell_i+d_v$.

Choose a nearest GPU neighbor $t$ of $v$, whether or not its link was
used. Follow a simple path from $t$ to the group. Its last spoke,
renumbered first, has an endpoint still connected to $t$ after deletion
of the group. Apply Figure~\ref{fig:pfbranch}.

\begin{pfdiagram}{fig:pfbranch}{Eliminating a one-sided branch.
The first endpoint remains connected to $t$ along the dotted path.
Each other endpoint uses its own forwarding visit to $v$ on the right.}
\pfpicture{19}
\end{pfdiagram}

The new paths cost
\[
 \sum_{i=2}^q(\ell_i+d_v)\le\sum_{i=1}^q\ell_i+(q-2)d_v,
\]
which the original spoke prices cover. After all replacements, suppress
forwarding visits and prune cycles. This gives an allowed tree of length
at most the trace price. Each trace therefore costs at least $W$.

Each wire was counted at most $k$ times. Thus a slice costs at least
$2kW/k=2W$, proving~\eqref{pf:full-price}.

\subsection{Achievability by tree packing}

The maximum total tree rate subject to link loads at most $b$ has dual
$\min\{b\cdot\ell:\ell\ge0,\ W(\ell)\ge1\}$. By~\eqref{pf:full-price},
even an unrestricted schedule cannot exceed this minimum. Conversely,
reduce each tree toward a GPU and broadcast back. Each undirected
traversal consumes exactly one use of each direction. LP duality therefore
gives equality, and multiplying the rates by the duration gives the
weights in the statement. When every switch is full, identifying all
visits to a site and pruning cycles gives ordinary Steiner trees.

\subsection{Algorithms and complexity when all switches are full}

\paragraph{From a cheapest tree to the rate.}
Number the undirected links $1,\ldots,h$. Let $\chi_T$ denote the
incidence vector of a Steiner tree. By clipping dual prices at one,
\[
 Y=\{y\in[0,1]^h:\chi_T\cdot y\ge1\text{ for all }T\},\qquad
 f(b)=\min_{y\in Y} b\cdot y = D/\Topt{AR}(b).
\]
For $b$ with zero entries use the minimum as the definition of $f$.
A cheapest tree at costs $y$ separates the tree inequalities of $Y$.
Rational separation and optimization~\cite{pfGLS} give the rate.

\paragraph{From a rate oracle to a cheapest tree.}
By packing duality, $f(b)\ge1$ says exactly that $b$ dominates a convex
combination of tree vectors. Minimizing the given nonnegative costs over
$K=\{b\in[0,2]^h:f(b)\ge1\}$ therefore gives the minimum tree cost.
The following separation oracle uses only strictly positive capacities
on the original graph.

\begin{pfcode}{alg:steiner}{\pfcall{Separate}$(b)$ \quad Separate $K$ using the value oracle $f$}
\pfstep{\textbf{if} $b\notin[0,2]^h$ \textbf{then return} a violated box inequality.}
\pfstep{Clear denominators to get $a=Lb$ with $L$ a positive integer.}
\pfstep{Set $H=h^h$, $\epsilon=1/(4H^2)$, $a'_i=a_i+\epsilon^i$, and $\delta=\epsilon^{h+1}$.}
\pfstep{Query $z\gets f(a')$.}
\pfstep{\textbf{for} $i=1,\ldots,h$ \textbf{do}}
\pfstep[1]{$y_i\gets(f(a'+\delta\mathbf e_i)-z)/\delta$.}
\pfstep{\textbf{if} $b\cdot y<1$ \textbf{then return} the cut $x\cdot y\ge1$.}
\pfstep{\textbf{return} feasible.}
\end{pfcode}

By Cramer's rule every vertex of $Y$ has a common coordinate denominator
at most $H$. For two vertices the first differing entry in the tuple
$(a\cdot y,y_1,\ldots,y_h)$ differs by at least $H^{-2}$.
The geometric tail in the perturbed objective consumes less than half
this gap at its scale. Thus $a'$ selects the lexicographically first
minimizer with margin at least $\epsilon^h/(2H^2)>\delta$.
All difference queries select that same vertex, so line 6 recovers its
coordinates exactly. All bit lengths are polynomial. Optimizing over $K$
now gives the cost~\cite{pfGLS}. To recover a tree, try penalizing each
link in turn by more than the sum of all original costs. Keep a penalty
exactly when the optimum is unchanged. The unpenalized links then form
an inclusion-minimal optimal connection.

\paragraph{Hardness and tractable cases.}
Use the incidence graph in Figure~\ref{fig:pfsteiner} (left), with
$E=\{rS:S\in\mathcal S\}\cup\{Su:u\in S\}$ for a Set Cover instance
$\mathcal S$ on universe $U$, and terminals $\{r\}\cup U$.
A unit-cost tree using $j$ sets has cost $j+|U|$, and each cover
supplies such a tree. This proves hardness.

\begin{pfdiagram}{fig:pfsteiner}{Set Cover reduction and a width certificate for a hierarchy.
In the left example all links cost one. On the right a bag at $v$ consists
of $v$ and all switch ancestors, including tied domains.}
\pfpicture{20}
\end{pfdiagram}

 For few terminals use
Dreyfus--Wagner~\cite{dreyfus1971steiner}. For few switches enumerate
switch subsets and take induced MSTs~\cite{kruskal1956shortest}.
For logarithmic treewidth combine the width approximation
of~\cite{bodlaender2016approximation} with the single-exponential
algorithm of~\cite{bodlaender2015deterministic}. In a bipartite hierarchy
of laminar switch neighborhoods, order equal neighborhoods in a chain
and attach each GPU below its smallest containing switch. The bags in Figure~\ref{fig:pfsteiner} (right), joined to the parent
bags, cover every edge and satisfy running intersection. Their width is
at most the depth, counting ties.
The planar and rooted-minor cases follow respectively
from~\cite{erickson1987send,kisfaludi2019faces}
and~\cite{groenland2024rooted}.

\subsection{Two-tier networks}

\begin{pfdiagram}{fig:pftiers}{Two-tier example, with one capacity per direction.
For three remaining components $A,B,C$, the full root uses three ports.
A forwarding root uses four, with both dashed boxes denoting the same switch.}
\pfpicture{21}
\end{pfdiagram}

For Example~\ref{ex:twotier}, write $P=D/T$. Before using the root ports
of Figure~\ref{fig:pftiers},
the weighted number of components in box $j$ is at least
\[
 R_j=P+(s_j-1)(P-d_j)^+ .
\]
Indeed, $a$ local spokes save at most $(1-1/s_j)a$ components and
at least one component remains. Every component needs a port, so
$R_j\le s_jr_j$. At rate $P$ use the whole local star with probability
$\min(1,d_j/P)$, otherwise none. This attains $R_j$.

\paragraph{Full root.}
Attach each component once. Uniform permutations within each box balance
its ports. The two inequalities $P\le s_jr_j$ and
$s_jP\le s_jr_j+(s_j-1)d_j$ give exactly part (a).

\paragraph{Forwarding root.}
Each connection now uses two ports, so $2(\sum_j R_j-P)\le\sum_j s_jr_j$.
Conversely, given $t$ components, form a tree on them by assigning each
of the $t-2$ entries of a Pr\"ufer code to a box proportionally to its
slack $s_jr_j-R_j$, and then to a component in that box. Every component
uses one port plus its occurrences in the code. The expected loads fit
since $P\,\mathbb E(t-2)\le\sum_j(s_jr_j-R_j)$, with no extra entries
needed when the total slack is zero. Route every tree edge through the
root and symmetrize within boxes. Expanding the positive parts as a
maximum over subsets gives part (b). For identical boxes
$2(BR_j-P)\ge BR_j$ makes the individual constraint redundant, and
the remaining ratio is fractional linear in $|J|$, so one endpoint wins.

\subsection{The coding example}

In Example~\ref{ex:coding} at least two switches are necessary, hence
at least five links. To attain rate $9/5$, use the mixture in
Figure~\ref{fig:pfcoding}.

\begin{pfdiagram}{fig:pfcoding}{The two tree shapes for Example~\ref{ex:coding}, before uniformly
permuting the three nonzero indices. Both have five links.}
\pfpicture{22}
\end{pfdiagram}

The expected numbers of links at $v_0$ and elsewhere are $5/3$ and $10/3$, giving
load $5/9$ on every link. In the coded scheme $u_3$ returns $a_1+b_2$,
canceling the two unwanted terms in the respective sums. Any two of
$a,b,a+b$ suffice to decode. Opposite directions stream concurrently.

\section{Equal shards}\label{pf:equal}

\begin{pfstatement}{thm:equal}
In a symmetric-duplex network with forwarding switches only,
$\Topt{AR}=2\Topt{AG}$ if and only if every GPU is on the receiving
side of some tight AllGather cut.
\end{pfstatement}

\subsection{Equality requires a partition into tight receiving sides}

For nonempty proper GPU sets $A$ put
\[
 q=\min_A\frac{\cut(A)}{N-|A|}.
\]
By symmetry, $\cut(A)=\cut(\VG\setminus A)$. Theorem~\ref{thm:agv}
gives $\Topt{AG}=D/(Nq)$, and the minimizing $A$ are exactly the tight
receiving sides of Definition~\ref{def:tight}. For a GPU partition $\Pi$
with at least two parts,
\[
 \sum_{A\in\Pi}\cut(A)\ \ge\
 q\sum_{A\in\Pi}(N-|A|)=Nq(|\Pi|-1).
\]
By Theorem~\ref{thm:ar} equality of the two times in the statement
therefore holds precisely when some partition attains equality here.
Every one of its parts must minimize the ratio.

\subsection{A cover by tight receiving sides gives a partition}

Each minimizer has size at most $N/2$ by comparison with its complement.
Two intersecting minimizers $A,B$ thus have proper union. The terminal
cut function is submodular, as follows by taking the intersection and
union of minimizing physical sides. Consequently
\[
 q(2N-|A|-|B|)=\cut(A)+\cut(B)
 \ge\cut(A\cap B)+\cut(A\cup B)\ge q(2N-|A|-|B|).
\]
The union is again a minimizer. The inclusion-maximal minimizers are
therefore disjoint and give the required partition whenever they cover
the GPUs.

\section{Variable shards}\label{pf:variable}

\begin{pfstatement}{thm:variable}
In a symmetric-duplex network with forwarding switches only, the minimum
AllGatherV time over nonnegative shards totaling $D$ is
\[
 \Tmin=\max_{\mathcal Q}
       \frac{(|\mathcal Q|-1)D}{\sum_{A\in\mathcal Q}\cut(A)},
\]
where $\mathcal Q$ ranges over families of at least two disjoint nonempty
GPU sets. We have $\Topt{AR}=2\Tmin$ exactly when a maximizing family
partitions $\VG$.
\end{pfstatement}

\subsection{Lower bound from disjoint receiving sides}

Write $x_v=D_v/D$ and $x(A)=\sum_{v\in A}x_v$. At time $t$ the
receiving-side constraints of Theorem~\ref{thm:agv} are
\[
 x(A)\ge f_t(A):=1-t\cut(A)/D
       \qquad(\emptyset\ne A\subseteq\VG).
\]
The full-set constraint uses $\cut(\VG)=0$. For disjoint $A$ the left
sides sum to at most one. Rearranging $\sum_{A\in\mathcal Q} f_t(A)\le1$
gives the lower bound.

\subsection{Constructing shards at the bound}

Start with $x_v=1$ at every GPU and decrease each coordinate as far as
the lower bounds and nonnegativity permit. The slack available at $v$
is the minimum of $x(A)+t\cut(A)/D-1$ over $A\ni v$. A single cut in
Figure~\ref{fig:pfmincuts} (right, with $i=v$) finds this minimum, including
the possibility $A=\VG$.

\begin{pfcode}{alg:shards}{\pfcall{Shards}$(t)$ \quad Find shards for time $t$ or certify infeasibility}
\pfstep{Scale all directed capacities by $t/D$. Add a sink $z$ and arcs $v\to z$ of capacity $x_v\gets1$ for all GPUs.}
\pfstep{\textbf{for each} GPU $v$ \textbf{do}}
\pfstep[1]{$q\gets$ minimum $v$--$z$ cut capacity in the current graph.}
\pfstep[1]{$x_v\gets x_v-\min\{x_v,q-1\}$. Update the capacity of $v\to z$ to $x_v$.}
\pfstep{\textbf{if} $\sum_v x_v=1$ \textbf{then return} $(Dx_v)_{v\in\VG}$.}
\pfstep{\textbf{return} infeasible.}
\end{pfcode}

All lower bounds remain valid. Every positive final coordinate lies in
a tight set because a bound stopped its decrease, and later coordinates
can only decrease. Intersecting tight sets have tight union by
supermodularity of $f_t$ on intersecting sets. Thus the maximal tight
sets are disjoint and cover the support. If $t$ satisfies the claimed
bound, their $f_t$ values sum to at most one, also immediate for a
single set. This gives $x(\VG)\le1$, and the full-set constraint gives
the reverse inequality. This proves achievability and the algorithm.
Restricting the maximum to partitions gives exactly $\Topt{AR}/2$ by
Theorem~\ref{thm:ar}, proving the equality criterion.

\subsection{When all GPU bandwidth can be used}

\begin{pfstatement}[Corollary]{cor:gpu}
Put $b_v=c^+(v)$, $C=\sum_{v\in\VG}b_v$ and $P=C/(N-1)$.
If all $b_v$ are equal, then $\Topt{AR}=2D/P$ if and only if
$\Topt{AG}=D/P$. If every $b_v\le P$, then $\Topt{AR}=2D/P$ if and only
if $\Tmin=D/P$. At equality the unique optimal shards in the latter
case are $D_v=D(1-b_v/P)$.
\end{pfstatement}

The singleton partition and $\cut(\{v\})\le b_v$ give
$\Topt{AR}\ge2D/P$. At equality, apply the partition bound to a
nonempty proper set $A$ and the outside singletons to obtain
\[
 \cut(A)\ge P(N-|A|)-\sum_{v\notin A}b_v .
\]
For $x_v=1-b_v/P$ the right side equals $P(1-x(A))$. These fractions
sum to one and, when nonnegative, meet all constraints at $D/P$.
Conversely, the singleton receiving constraints at this time require
at least these fractions, making them unique. For equal bandwidths they
are $1/N$. Both reverse implications follow from
$2D/P\le\Topt{AR}\le2\Tmin\le2\Topt{AG}$.

\section{Why serial Scan suffices}\label{pf:serial}

\begin{pfstatement}{thm:serial}
For Scan on any network with arbitrary merge and copy permissions and
any nonnegative link prices, a placement of the serial MCG of
Definition~\ref{def:serial} minimizes cost over all placed MCGs.
Consequently serial placements attain $\Topt{Scan}$.
\end{pfstatement}

We prove the stronger assertion that each placement can be made serial
without increasing the number of uses of any directed link.

\subsection{Selecting disjoint portions of the computation}

Split any simultaneous merge and copy into consecutive local operations.
Give each useful wire the level of its largest contributing rank.
Levels never decrease along a path. For $i<N$, follow the unique path
from $x_i$ to $y_{i+1}$. It has level $i$ up to the merge $v_{i+1}$
introducing rank $i+1$, then level $i+1$. Denote the two portions by
$Q_i,S_{i+1}$.

For $2\le i\le N$ the path $W_i$ from $x_i$ to $y_i$ passes through
$v_i$, since this is where $x_i$ joins the path from $x_{i-1}$ to
$y_i$. Write $W_i=R_iS_i$. For $1<i<N$, paths $W_i$ and $Q_i$ share
a prefix $P_i$ and split at a copy $u_i$. They must split since $W_i$
cannot acquire rank $i+1$, and cannot rejoin by uniqueness. Write
$Q_i=P_iB_i$ and $B_1=Q_1$. All $W_i$ and $B_i$ are wire-disjoint,
by the split at a given level and by distinct levels otherwise.

\subsection{Placing the serial merges and copies}

\begin{pfdiagram}{fig:pfserial}{The two orders on $W_i$. The left placement keeps both sites.
On the right, discard the dotted segment and perform both operations at $g_i$,
the common site of $x_i$ and $y_i$.}
\pfpicture{23}
\end{pfdiagram}

At step $i$, $B_i$ carries $y_i$ to the next merge. Process ranks
backward as in Figure~\ref{fig:pfserial} so only route endpoints change.
Juxtaposition denotes concatenation of directed walks.

\begin{pfcode}{alg:serial}{\pfcall{Serialize}$(W,B)$ \quad Reuse the selected wires for serial Scan}
\pfstep{Keep $y_1=x_1$ locally. Set $B_{N-1}\gets B_{N-1}S_N$ and merge at $g_N$ with local $x_N$.}
\pfstep{\textbf{for} $i=N-1,\ldots,2$ \textbf{do}}
\pfstep[1]{\textbf{if} $v_i$ precedes $u_i$ on $W_i$ \textbf{then}}
\pfstep[2]{Route $x_i$ along $R_i$ and merge it at $v_i$ with the prefix arriving on $B_{i-1}$.}
\pfstep[2]{Follow $W_i$ to $u_i$. Copy there onto the rest of $W_i$ and onto $B_i$.}
\pfstep[1]{\textbf{else}}
\pfstep[2]{$B_{i-1}\gets B_{i-1}S_i$ and $B_i\gets P_iB_i$.}
\pfstep[2]{Merge at $g_i$ with local $x_i$. Keep one copy locally and send the other on $B_i$.}
\pfstep{\textbf{return} the serial placement after deleting cycles from each route.}
\end{pfcode}

The first branch retains the original merge and copy sites. In the
second, $S_i$ delivers the preceding prefix to $g_i$ and $P_i$ takes
the new prefix back to the start of $B_i$. These segments are disjoint
because $u_i$ precedes $v_i$. The unused middle of $W_i$ and $R_N$
can be discarded. This proves the claimed linkwise domination, which
implies both price optimality and, by substitution in~\eqref{pf:lp},
schedule optimality.

\section{Computing an optimal Scan schedule}\label{pf:scanalg}

\begin{pfstatement}{thm:scanalg}
On an arbitrary network, $\Topt{Scan}$ and an optimal schedule with
$O(N(m+n))$ placed MCGs are computable in polynomial time by an LP with
$O(N(m+n))$ variables. For polynomially bounded positive integer capacities
an exact solution takes $O(m^{4+o(1)})$ expected real arithmetic operations.
\end{pfstatement}

\subsection{The layered flow LP}

By Theorem~\ref{thm:serial} and its proof it suffices to place the chain
\[
 g_1,\ \vm_2,\ \vc_2,\ \ldots,\ \vm_{N-1},\ \vc_{N-1},\ g_N
\]
with the last merge at $g_N$. Send $D$ units from $g_1$ to $g_N$ on
the layers of Figure~\ref{fig:pflayerscan}, one per leg. Let $p_{ix}$
and $q_{ix}$ be the merge and copy transition flows at site $x$, zero
at forbidden sites.

\begin{pfdiagram}{fig:pflayerscan}{One step in the layered Scan graph. Blue arrows are local transitions.
Dashed arrows represent the two side flows on $G$. Each transition joins
two copies of the same physical site.}
\pfpicture{24}
\end{pfdiagram}

For each $1<i<N$ add two flows on $G$, one bringing in $x_i$, the other
delivering $y_i$. Their respective net outflows at site $x$ are
\[
 D\mathbf1_{\{x=g_i\}}-p_{ix},\qquad q_{ix}-D\mathbf1_{\{x=g_i\}} .
\]
All flows are nonnegative. Minimize $T$ subject to total flow over all
copies of physical arc $e$ being at most $Tc_e$. Every schedule in this
serial form projects to a feasible solution. The formulation has
$O(N(m+n))$ variables and constraints.

\subsection{Recovering placements from flows}\label{pf:match}

For two lists of equal total volume, \emph{match} the first entries by
their smaller residual volume, output the joined piece, and remove each
exhausted entry. Continue to exhaustion. Lists of lengths $a,b>0$ produce
at most $a+b-1$ pieces, since the final step exhausts both lists.

\begin{pfcode}{alg:scanpaths}{\pfcall{ScanPaths}$(p,q,\text{flows})$ \quad Decompose a feasible LP solution}
\pfstep{Delete cycles and decompose the layered flow into weighted chain paths $\mathcal L$.}
\pfstep{\textbf{for} $i=2,\ldots,N-1$ \textbf{do}}
\pfstep[1]{Decompose the input flow using a temporary sink with arcs of volumes $p_{ix}$ from $x$.}
\pfstep[1]{Decompose the output flow using a temporary source with arcs of volumes $q_{ix}$ to $x$.}
\pfstep[1]{\textbf{for each} site $x$ \textbf{do}}
\pfstep[2]{Match the pieces in $\mathcal L$ merging at $(i,x)$ to the input paths ending at $x$.}
\pfstep[2]{Match the pieces in $\mathcal L$ copying at $(i,x)$ to the output paths starting at $x$.}
\pfstep[2]{Keep the refined pieces in $\mathcal L$, with their attached routes.}
\pfstep{\textbf{return} $\mathcal L$ after removing the temporary arcs.}
\end{pfcode}

No cycle crosses a transition. Temporary arcs also represent local
deliveries by paths of zero physical length. The prescribed balances
make every match possible. Each refinement adds at most the size of the
new list, and flow decomposition uses at most one path per exhausted arc.
Thus $O(N(m+n))$ complete placements suffice. A rational LP solver and
this decomposition give the polynomial-time claim.

\subsection{Pricing a placement}

For the sharper arithmetic bound normalize $D=1$. A serial placement
with simple routes has a link-count column $a$ with $0\le a_e\le H=4N$,
since there are fewer than $4N$ routes. By~\eqref{pf:lp} the desired time
per byte is
\[
 \max_{\ell\in K} F(\ell),\qquad
 K=\{\ell\ge0:c\cdot\ell\le1\},\qquad F(\ell)=\min_a a\cdot\ell .
\]
Price the chain by a shortest path in the layered graph. Charge each
merge transition at $x$ the distance from $g_i$ to $x$, and each copy
transition the distance back to $g_i$. Omit unreachable transitions.
Dijkstra searches on $G$ and its transpose supply these costs and the
side routes. The resulting column and its placement take
$\widetilde O(N(m+n))=\widetilde O(m^2)$ work.

\subsection{An exact solution in the claimed arithmetic bound}

Use the cutting-plane guarantee of Section~\ref{pf:ar-cuts} twice.
Choose an integer $P=m^{O(m)}$ sufficiently large as specified below,
and run each search to radius $P^{-30}$. Both have dimension $O(m)$
and polynomial outer radius, hence use $\widetilde O(m^2)$ steps.

\begin{pfcode}{alg:scanexact}{\pfcall{SolveScan}$(G,c,D)$ \quad Recover a certified optimum}
\pfstep{Initialize $L\gets0$. Keep one serial placement priced at $\ell=0$.}
\pfstep{Run cutting planes on $K$. At each feasible query $\ell$ do the following.}
\pfstep[1]{Find a minimizing column $a$ by the layered shortest path. Set $L\gets\max(L,a\cdot\ell)$.}
\pfstep[1]{Cut by $a\cdot(\ell'-\ell)\ge0$, storing the placement with the cut.}
\pfstep{Let $a_1,\ldots,a_j$ be the initial column and those of the surviving price cuts.}
\pfstep{Draw independent uniform integers $r_i\in\{1,\ldots,P^4\}$.}
\pfstep{On the restricted LP~\eqref{pf:restricted}, cut toward smaller $P^8t+r\cdot x$. Keep the best feasible query.}
\pfstep{Set all rows with slack below $P^{-2}$ there to equality and solve exactly.}
\pfstep{Check feasibility, full active rank and $t-L<P^{-2}$. Restart on failure or a missed work bound.}
\pfstep{\textbf{return} time $Dt$ and the stored placements with positive volumes $Dx_i$.}
\end{pfcode}

In either run, separate violated feasibility constraints before making
objective cuts. If no feasible query is found in the second run, restart.

\paragraph{Why the retained columns suffice.}
For any nonempty sublist the maximum of its lower envelope has denominator
at most $P$, by Cramer's rule on $0\le t\le\min_i a_i\cdot\ell$ over
$K$. Also $K$ contains a ball of radius $1/P$. If the retained envelope
reached $L+P^{-4}$, mix its maximizer with that ball in proportion
$1-P^{-6}$ to $P^{-6}$. All retained prices fall by at most $HP^{-6}$
since $c_e\ge1$. We obtain a ball of radius $P^{-7}$ satisfying every
surviving cut, contradicting termination. The retained optimum lies
between the true optimum and $L+P^{-4}$. The denominator gap $P^{-2}$
forces the two optima to coincide.

\paragraph{Recovering exact weights.}
There are $j=O(m)$ columns. Eliminate one weight in the restricted LP
\begin{equation}\label{pf:restricted}
 x\ge0,\qquad \sum_i x_i=1,\qquad \sum_i x_i a_i\le tc,
 \qquad 0\le t\le H+1 .
\end{equation}
The uniform weights and $t=H+1/2$ admit a ball of radius $1/P$ in the
remaining variables. Choose $P$ from the outset to bound the number of
vertices, their common coordinate denominators at each vertex, row norms
and diameter. This is possible with the stated size because there are
only $O(m)$ integer rows of polynomial magnitude.

The factor $P^8$ prioritizes $t$. For two vertices with equal $t$,
conditioning on all but one differing weight's random coefficient leaves
tie probability at most $P^{-4}$. Thus the perturbed optimum is unique
except with probability at most $P^{-2}$. Mixing an optimum with the
inball in proportion $1-P^{-21}$ to $P^{-21}$ shows that the best
feasible query has error at most $P^{-10}$, since the objective range
is below $P^{10}$. Otherwise the surviving cuts contain the resulting
ball of radius $P^{-22}$.

Vertex objective gaps are at least $P^{-2}$. With a unique optimum, at
most $P^{-8}$ of any convex representation of this query is off that
vertex. Its active rows therefore have query slack at most $P^{-6}$,
while its other rows have vertex slack at least $1/P$. Line 8 identifies
exactly the active rows. The final checks certify optimality independently
of uniqueness, since any feasible vertex strictly above the true optimum
would have $t-L\ge P^{-2}$. Each step costs $\widetilde O(m^2)$ including
amortized overhead. Restarting failed trials with a constant-factor
work allowance gives the claimed expected bound. Project the returned
schedule to the layered LP to recover an optimal flow as well.

\section{Prescribed computation graphs}\label{pf:prescribed}

\begin{pfstatement}{thm:prescribed}
Fix $w$. Suppose each block has a prescribed MCG whose underlying
undirected graph has treewidth at most $w$. An optimal schedule using
only placements of those MCGs, if one exists, is computable in polynomial
time.
\end{pfstatement}

\subsection{An LP for local placements and routing}

For each block $k$ find and root a bounded-width tree decomposition
of its logical graph~\cite{bodlaender2016approximation}. In each bag $B$
give every legal assignment $\phi:B\to V$ a nonnegative mass
$z_{B,\phi}$, totaling $D_k$. Pin inputs and outputs and respect site
permissions. For adjacent bags $B,C$ and each assignment $\psi$ on
$S=B\cap C$ impose
\[
 \sum_{\phi:\phi|_S=\psi}z_{B,\phi}
   =\sum_{\theta:\theta|_S=\psi}z_{C,\theta}.
\]
For each wire $u\to v$ choose a bag containing both ends. Let
$z_{uv}(x,y)$ be the sum of its masses assigning $(u,v)$ to $(x,y)$.
Route that amount as in Figure~\ref{fig:pfbags}, free when $x=y$.

\begin{pfdiagram}{fig:pfbags}{Gluing placements and routes.
On the left the bags agree on the two shared sites assigned to $v,w$.
On the right the mass of a wire with fixed endpoints splits among physical paths.}
\pfpicture{25}
\end{pfdiagram}

Minimize $T$ subject to aggregate load at most $Tc_e$ on every arc.
Every schedule projects to these variables. There are $n^{O(w+1)}$
assignments per bag and at most $n^2m$ flow variables per wire.

\subsection{Reconstructing a schedule}

\begin{pfcode}{alg:bags}{\pfcall{JoinBags}$(z,\text{flows})$ \quad Reconstruct one block at a time}
\pfstep{Start a list of partial placements with the positive root-bag masses.}
\pfstep{\textbf{for each} nonroot bag $C$ in parent-before-child order \textbf{do}}
\pfstep[1]{Group the current list and the assignments of $C$ by their common separator assignment.}
\pfstep[1]{Within each group, match by volume as in Section~\ref{pf:match} and extend the placements.}
\pfstep{\textbf{for each} logical wire and ordered pair of endpoint sites \textbf{do}}
\pfstep[1]{Decompose its flow into paths, discarding cycles and using an empty path for a local wire.}
\pfstep[1]{Match these paths by volume to placements with those endpoints and attach the routes.}
\pfstep{\textbf{return} the resulting weighted placements.}
\end{pfcode}

By running intersection, every previously assigned vertex of a new bag
lies in the parent separator. Thus the joins are consistent and preserve
all bag marginals. In particular the endpoint masses used for routing
are correct. Every refinement adds at most the length of the new list,
so both the LP and the recovered schedule have polynomial size. The
two directions also show that LP infeasibility certifies impossibility.

\section{Resharding}\label{pf:reshard}

\begin{pfstatement}{thm:reshard}
Block $k$ has one input of size $D_k$, nonempty holder set
$H_k=V_{\mathrm{hold}}(k)\subseteq\VG$ and receiver set
$R_k=V_{\mathrm{recv}}(k)\subseteq\VG$. Only $H_k\cup R_k$ may copy it.
The bandwidth time is polynomial-time computable and equals
\[
 \max_{\ell\ge0,\ \ell\ne0}
 \frac{\sum_k D_k\,\mathrm{cost}_k(\ell)}{\sum_e c_e\ell_e}.
\]
Here $\mathrm{cost}_k(\ell)$ is the minimum placement cost, equivalently
the cost of a minimum directed out-tree on $R_k\setminus H_k$ and a
root representing the holders, using shortest-path prices.
\end{pfstatement}

\subsection{Pricing a single block}

With one input, a useful merge of two copies would duplicate a contribution.
Thus the only useful branching is copying. A holder can supply a fresh
copy for free. Thus the root $r$ in Figure~\ref{fig:pfreshard} uses
$d_\ell(H_k,j)=\min_{h\in H_k}d_\ell(h,j)$ for each $j$ separately.

\begin{pfdiagram}{fig:pfreshard}{A priced out-tree and a realization. Root edges can choose different
holders. Only the receiver $u$ makes an extra copy in this example.}
\pfpicture{26}
\end{pfdiagram}

\begin{pfcode}{alg:reshard}{\pfcall{PriceBlock}$(k,\ell)$ \quad Find a cheapest placement}
\pfstep{$U\gets R_k\setminus H_k$. \textbf{If} $U=\varnothing$ \textbf{then return} the empty placement of cost zero.}
\pfstep{Compute directed shortest-path distances from $H_k$ jointly and from each $i\in U$ separately.}
\pfstep{On $\{r\}\cup U$ price $rj$ at $\min_{h\in H_k}d_\ell(h,j)$ and $ij$ at $d_\ell(i,j)$ for distinct $i,j\in U$.}
\pfstep{Omit infinite distances. Find a minimum out-arborescence rooted at $r$.}
\pfstep{\textbf{return} the tree price and its routes, starting each root edge at a minimizing holder.}
\end{pfcode}

To see optimality, split a placement's transmissions at every occurrence
of a permitted copy site. For each $j\in U$ keep the segment ending at
its first arrival in topological order. The segment starts at a holder
or at a receiver reached strictly earlier. The kept segments use disjoint
wire occurrences because their interiors cannot copy. After identifying
the holders, the parent relation therefore gives a rooted out-tree at
no greater cost. Conversely, expanding the tree into shortest paths gives
a legal placement. Intermediate sites need only forward.

\subsection{Optimizing the prices}

Normalize~\eqref{pf:lp} by $c\cdot\ell=1$, which gives the ratio by
homogeneity. Introduce one nonnegative variable $z_k$ per block and
maximize $\sum_k D_k z_k$ subject to $z_k$ being at most every routed
tree price for that block. A minimum branching~\cite{pfBranch} in
Algorithm~\ref{alg:reshard} separates these inequalities. Simple routes
suffice, so rows have polynomial encodings. Rational separation and
optimization~\cite{pfGLS} give the exact value in polynomial time.
With a single holder and receiver per block this is precisely fractional
multicommodity flow.

\section{AllGather with link delay}\label{pf:aglat}

\begin{pfstatement}{thm:aglat}
Assume no switches, common link delay $\alpha>0$ and $D/N$ bytes per
GPU. Write $W_0=\Topt{AG}$ and let $g=s_{\max}$ be the largest size
of a tight receiving side.
\begin{enumerate}[label=(\alph*)]
\item If $W_0\ge\alpha/g$, then $\Tlat{AG}\ge W_0+(2-1/g)\alpha$.
\item On an Eulerian graph, $\Tlat{AG}=W_0+\alpha$ for all large $D$
if and only if $g=1$.
\item Suppose $G$ is Eulerian, $g\ge2$, and all nonsingleton tight
receiving sides have size $g$. For large $D$ the bound in (a) holds
with equality exactly when, in every such side $A$, each vertex receives
external capacity $c^-(A)/g$ and every internal directed link between
distinct vertices has capacity at least $c^-(A)/g$.
\item For any bandwidth-optimal out-tree packing of depth $h$,
$\Tlat{AG}\le W_0+h\alpha$ for every $D$.
\item On the box network of Appendix~\ref{sec:lat},
$\Tlat{AG}=(B-1)D/(Nr)+(2-1/s)\alpha$ whenever this expression is
at least $3\alpha$.
\end{enumerate}
\end{pfstatement}

\subsection{Last entries into a tight set, parts (a)--(c)}

Put $L=D/N$ and $W_0=\beta L$. With no switches the source-cut proof in
Appendix~\ref{pf:agv} works without balance, so $\beta$ is least such
that $\beta c^-(W)\ge N-|W|$ for every nonempty proper receiving set $W$.
For completion at time $T$ the last useful injection time is $X=T-\alpha$.

Fix a tight set $W$ of size $g$. Put $C=c^-(W)$ and let $e_y$ be the
ingress capacity at $y$ from outside $W$. Trace the outside data needed
by $w\in W$ to their last entries into $W$. The deadlines in
Figure~\ref{fig:pflast} give
\begin{equation}\label{pf:last}
 C W_0=(N-g)L\le e_w X+(C-e_w)(X-\alpha)^+ .
\end{equation}
Sum over $w$. If $X<\alpha$ this gives $gW_0\le X$, impossible under (a).
Otherwise the same sum gives
\[
 X\ge X_*:=W_0+(1-1/g)\alpha .
\]
This proves (a) and necessity in (b).

\begin{pfdiagram}{fig:pflast}{Entry at $y$ for delivery to $w$.
The left panel gives the latest useful injection times.
On the right the dashed route diverts part of the load from a saturated $yw$
to an internal arc with spare capacity.}
\pfpicture{27}
\end{pfdiagram}

At equality all inequalities~\eqref{pf:last} are tight, forcing
$e_w=C/g=:e_W$ at every vertex. For $y\ne w$ fix
$0<q<\min(\alpha,X_*-\alpha)$, possible for large $D$. Last entries at
$y$ injected in $[X-\alpha-q,X-\alpha]$ for $w$ must go directly to $w$
in $[X-q,X]$. We may replace $e_y q$ on the right of~\eqref{pf:last}
by $\min(e_y,c_{yw})q$. Even along a sequence $X\downarrow X_*$ this
forces $c_{yw}\ge e_W$, giving the remaining necessity in (c).

\subsection{Reserving trees for equality, parts (b) and (c)}

Assume the sufficient conditions of (b) or (c). By the cut argument of
Appendix~\ref{pf:equal}, valid for balanced cuts, tight sets have size
at most $N/2$ and intersecting ones have tight union. Thus the nonsingleton
tight sets $W$ are disjoint bidirected cliques of size $g$, absent in (b).
Call an arc entering such a clique an \emph{entry}.

Two observations supply the trees. First, deleting any tight set $A$
leaves a vertex reaching the entire remainder. Otherwise two source
components $U,V'$ there would require
\[
 2N-|U|-|V'|\le\beta\big(c^-(U)+c^-(V')\big)
 \le\beta c^+(A)=N-|A|,
\]
which is impossible. Second, each $w\in W$ has a neighbor $\sigma(w)$
in $W$ with $c_{\sigma(w)w}>e_W$. Otherwise
$\beta c^-(w)\le\beta g e_W=N-g<N-1$.

Take out-trees connected inside each clique, by contracting the cliques
and expanding each to a star at its root or entry vertex. Balance and
connectivity give reachability from any root in the original graph. For
each of the following jobs reserve a separate tree of volume $\epsilon L$,
where $\epsilon>0$ will be small.
\begin{itemize}
\item On each arc $uv$, reserve an \emph{early} job in a tree rooted at
$u$ using $uv$ as a first hop.
\item On each nonentry $uv$ with tight singleton head $v$, reserve a
\emph{late} job to leaf $v$ by attaching it to a tree of $G-v$.
Contract the remaining cliques there, including the remainder of $v$'s
clique if applicable.
\item For each entry $uy$ into $W$, take a tree of $G-W$, followed by
$uy$ and the star from $y$ in $W$. Reserve this tree and, separately
for each $w\ne y$ with $c_{yw}=e_W$, a variant reattaching $w$ to
$\sigma(w)$ as in Figure~\ref{fig:pflast} (right). Mark $uy$ late and
its internal descendants as \emph{fan-out}.
\end{itemize}

For each $W$ also spread a final piece of volume $e_W\alpha$ on a tree
of $G-W$. Deliver the same piece directly to every $y\in W$, splitting
it among the incoming entries proportionally to their capacities.
This uses $c_e\alpha$ final copies on each entry $e$. Reserve idle volume
$\epsilon c_eX_*$ on nonentries with nontight head.

\paragraph{Completing the packing.}
Complete to volume $L$ per root within budgets $c_eX_*$ by the source-cut
test of Appendix~\ref{pf:agv}. Each nontight cut has slack linear in $L$,
covering $O(\epsilon L)+O(1)$ reservations for small fixed $\epsilon$
then large $L$, as do individual arcs and root supplies. For a tight set,
no idle volume enters. Every reserved tree uses one entry if rooted
outside and none otherwise, except for the final piece for $W$ itself.
Its excess $(g-1)e_W\alpha$ exactly consumes the slack
$c^-(W)(X_*-W_0)$. Thus all entries are saturated. Pad unused capacity
elsewhere with idle volume.

\subsection{Timing the reserved transmissions}

Take $H=N\alpha$, a sufficiently large constant $K$, $J=X_*-K$ and
$\tau=J+H$. Choose $K$ independently of $L$, then take $L$ large.
As a reference, stream each tree edge's volume over duration $J$ starting
one delay per preceding hop, hence by $H$. Keep unmarked jobs on these
profiles. This makes the data for final copies available by $\tau+\alpha$.
Early jobs have no predecessors and may run cumulatively ahead of their
profiles. Late jobs must stay cumulatively behind them, with their
fan-out scheduled separately.

\paragraph{Entries.}
On each entry inject the final copies at full capacity in
$[X_*-\alpha,X_*]$. In $[J,X_*-3\alpha]$ give each reattached variant
a fixed small fraction $\theta>0$ of the capacity left by unmarked jobs
and the star the rest, at least half. Then give the star all residual
capacity until the final copies begin.

For each late job send its remaining volume uniformly in $[H,J]$.
This is possible since the tail uses only $O(K)$ of its volume
$p=\epsilon L$. Its rate up to $J$ is at most $p/J$, because after
$\tau$ it receives a positive constant rate for $K-H-3\alpha$ time,
covering more than $pH/J$ for large $K$. It thus lags even a reference
starting at $H$, including in $[J,\tau]$. Give all residual entry
capacity to the early job. Up to $H$ it runs ahead because the late
volume grows linearly in $L$. From $H$ to $J$ all rates are constant,
and by conservation it finishes exactly at $J$.

\paragraph{Internal fan-out.}
Until $J$ forward on arrival. Hold unfinished fan-out from entries sent
before $\tau$. This backlog is bounded independently of $K$, since only
entries injected in the last $H+2\alpha$ before $\tau$ can contribute.
Forward entries sent from $\tau$ onward with exact hop offsets.

Until $X_*-3\alpha$ this leaves a uniform positive margin on every
internal arc. Arcs of capacity $e_W$ carry at most $(1-\theta)e_W$
because of their reattached variants. Larger arcs carry at most
$(1+g\theta)e_W$, which fits strictly for small enough $\theta$.
Later, direct traffic fits at $e_W$ and lingering second hops use
only larger arcs. Clear the backlog using at most half the margin
after $\tau+2\alpha$, serving first hops before second hops with one
delay between them. Large $K$ ensures completion before $X_*-3\alpha$.
All new fan-out injections finish by $X_*$.

\paragraph{Nonentries.}
On each nonentry $e$ give capacity left by unmarked jobs and fan-out
first to early volume $a$, then to late or idle volume $b$, sharing
the latter proportionally. Both grow linearly in $L$. Up to $J$,
unmarked and fan-out rates are bounded by their volumes divided by $J$.
The remaining rate is therefore at least
\[
 (a+b-c_eK)/J\ \ge\ \max(a,b)/J
\]
for large $L$. The early job runs ahead. After $\tau$ the margin above
leaves more than $bH/J$ capacity for late or idle jobs when $K$ is
large enough. Counting backward from $\tau$ with the rate bound up
to $J$ shows the late jobs lag even a reference starting at $H$.
This proves feasibility by $X_*+\alpha$, completing (b) and (c).

\subsection{Depth bound and box network, parts (d) and (e)}

For (d) stream each tree over duration $W_0$, starting each transmission
one delay per preceding hop. The rates never exceed their bandwidth
budgets and the last arrivals occur by $W_0+h\alpha$.

\begin{pfdiagram}{fig:pfboxes}{Box network with $B=s=3$. Rows are boxes, columns are indices.
Solid links have capacity $d$, dashed links $p=r/(B-1)$. The middle tree
also carries ordinary AllReduce pieces in reverse. At right all three center
indices exchange their partial sums.}
\pfpicture{28}
\end{pfdiagram}

For (e) use the box topology in Figure~\ref{fig:pfboxes}. Put
$p=r/(B-1)$ and $X=L/p+(1-1/s)\alpha$. The stated condition
is $X\ge2\alpha$. One box receives $(B-1)sL$ outside bytes through
capacity $sr$, so summing the last-entry inequalities as
in~\eqref{pf:last} gives $T\ge X+\alpha$.

\begin{pfcode}{alg:agbox}{\pfcall{GatherBoxes}$(L,p,s,\alpha)$ \quad Run concurrently at every GPU}
\pfstep{Reserve $\delta=p\alpha/s$ of the local shard. Send this piece to each local peer over $[0,\alpha]$.}
\pfstep{Send the other $L-\delta=p(X-\alpha)$ bytes on every outward link at rate $p$ in $[0,X-\alpha]$.}
\pfstep{Forward each such arrival immediately to every local peer.}
\pfstep{Send the unreserved local bytes to each local peer at rate $p$ in $[\alpha,X]$.}
\pfstep{In $[X-\alpha,X]$ send all $s$ reserved pieces on every outward link at rate $p/s$ per piece.}
\end{pfcode}

The last step uses matching offsets from the first, feasible since
$X-\alpha\ge\alpha$. Every GPU thus receives every reserved piece
directly from each other box. Forwarding uses local rate $r$ only in
$[\alpha,X]$, and $r+p\le d$. All arrivals finish by $X+\alpha$.
The same construction with zero delay gives $W_0=L/p$.

\section{AllReduce with link delay}\label{pf:arlat}

\begin{pfstatement}{thm:arlat}
Assume a switch-free symmetric-duplex graph, common link delay
$\alpha>0$ and $D$ bytes at each GPU. Write $W=\Topt{AR}$ and let
$b(A)$ count capacity once per duplex pair internal to $A$, with
$b=b(\VG)$. Tight partitions minimize the ratio in Theorem~\ref{thm:ar}.
\begin{enumerate}[label=(\alph*)]
\item If $W\ge2\alpha$, every tight partition $\Pi$ gives
\[
 \Tlat{AR}\ge W+
 \left(3-2\frac{\sum_{A\in\Pi}c^+(A)/|A|}{\sum_{A\in\Pi}c^+(A)}\right)\alpha .
\]
\item For all large $D$, $\Tlat{AR}=W+\alpha$ if and only if the singleton
partition is the unique tight partition. Equivalently,
$b(A)/(|A|-1)<b/(N-1)$ for every proper $A$ with $|A|\ge2$.
\item For every $D$, $\Tlat{AR}\le W+\Delta\alpha$ where $\Delta$ is
the maximum physical diameter in any chosen optimal tree packing for $\Phi$.
\item On the box network of Appendix~\ref{sec:lat}, for all large $D$,
$\Tlat{AR}=2(B-1)D/(Nr)+(3-2/s)\alpha$.
\end{enumerate}
\end{pfstatement}

\subsection{First and last transmission windows, part (a)}

Integrated loads give $X=T-\alpha\ge W$ for any completion time $T$.
Fix a tight $k$-part partition and write $C=\sum_{A\in\Pi}c^+(A)$, so
$CW=2(k-1)D$. If $W\ge2\alpha$, the first and last windows of length
$\alpha$ in $[0,X]$ have disjoint interiors. Mark each interpart
injection in the first window by its sender and in the last by its
receiver. The former can depend only on that sender and the latter can
serve only that receiver.

For each slice choose one uniformly random representative per part.
Keep unmarked transmissions and those marked by representatives. All
interpart hops on paths between representatives survive. The
first-departure count in Section~\ref{pf:ar-upper} thus gives at least
$2(k-1)$ retained interpart hops. A mark in $A$ survives with probability
$1/|A|$. Taking expectations, integrating, and using symmetry gives
\[
 CW\le C(X-2\alpha)+2\alpha\sum_{A\in\Pi}c^+(A)/|A|.
\]
Substitute $T=X+\alpha$ to obtain (a). Any nonsingleton part makes the
delay penalty strictly larger than $\alpha$, proving necessity in (b).

\subsection{Characterizing a single delay, part (b)}

Put $p=b/(N-1)$. For any $k$-part partition,
\[
 \tfrac12\sum_{A\in\Pi}c^+(A)-(k-1)p
       =\sum_{A\in\Pi}\big((|A|-1)p-b(A)\big).
\]
Taking a single nonsingleton part and all remaining vertices as singletons
proves the strict criterion from uniqueness. Summing the strict inequalities
gives the converse. Under this criterion $G-v$ is connected for each
$v$. Otherwise apply the strict bound to every component together with
$v$ and sum, obtaining $b<(N-1)p=b$.

\paragraph{Reserving initial and terminal jobs.}
For every ordered link $uv$ reserve a small positive rate on a spanning
tree rooted at $v$ with leaf $u$ attached by $uv$. The remaining rate
packs by Theorem~\ref{thm:ar}, since subtracting a tree preserves equality
for the singleton partition and all other partitions have slack.
Use the resulting packing for reduction and reverse broadcast. Each arc
now has a positive rate of initial jobs and of terminal jobs, from opposite
leaf choices.

\begin{pfcode}{alg:oneround}{\pfcall{OneDelay}$(W,\alpha)$ \quad Retime the reserved packing}
\pfstep{Let $h$ be the maximum number of hops on a dependency chain. Set $J\gets W-(h-1)\alpha$.}
\pfstep{For a job with $j$ hops on a longest preceding chain, use reference interval $[j\alpha,j\alpha+J]$.}
\pfstep{\textbf{for each} directed arc, concurrently \textbf{do}}
\pfstep[1]{Stream intermediate jobs uniformly on their reference intervals.}
\pfstep[1]{Give the residual capacity first to initial jobs and then to terminal jobs.}
\pfstep[1]{Within each class share capacity in proportion to job volume.}
\pfstep{\textbf{return} the resulting streams, with the last arrivals at $W+\alpha$.}
\end{pfcode}

In units of full-rate seconds on an arc let $I,M,F$ be the initial,
intermediate and terminal volumes. All arcs are saturated by the
singleton equality, so $I+M+F=W$. Since $I,F$ grow linearly in $D$,
for large $D$ we have $M+\max(I,F)\le J$. The residual rate is at least
$1-M/J$, hence at least both $I/J$ and $F/J$. Initial jobs therefore
run ahead of their references. Counting backward from $W$ shows that
terminal jobs lag even the latest reference, which starts at $W-J$.
Thus all dependencies hold, proving sufficiency.

\subsection{Diameter bound, part (c)}

\begin{pfdiagram}{fig:pfdiameter}{Even and odd tree diameters.
Single arrows show the reduction. Reverse them to broadcast, after the
simultaneous central exchange in the odd case.}
\pfpicture{29}
\end{pfdiagram}

Use Figure~\ref{fig:pfdiameter} on each tree. Both constructions use
each direction once. A reduction or broadcast within a half takes at
most $h$ hops, with one extra hop between the halves for odd diameter.
Thus no dependency chain exceeds the diameter. Stream for duration $W$ with the preceding-depth offsets
of Algorithm~\ref{alg:oneround}. The unchanged rates fit the capacities.

\subsection{The box network, part (d)}

Put $p=r/(B-1)$, so $d\ge Bp$. Divide the data equally by center box,
then by index within a box. Use the middle tree in Figure~\ref{fig:pfboxes}
for reduction and reverse broadcast, with the corresponding center and
index. Each directed
external link carries $2D/(Bs)$ and each local one $2D/s$. This attains
the box partition bound $W=2D/(Bsp)$. Thus the partition is tight and
(a) gives the claimed lower bound.

For large $D$ put $H=W/2+(1-1/s)\alpha\ge3\alpha$. Reserve $p\alpha$
bytes of each center's share. Its remaining $sp(H-\alpha)$ bytes are
ordinary. Use matching offsets at rate $p$ on every participating link
per center. The right panel of Figure~\ref{fig:pfboxes} gives the
reserved reduction. All intervals below are injection intervals.

\begin{pfcode}{alg:arbox}{\pfcall{ReduceBoxes}$(H,p,s,\alpha)$ \quad Overlap reductions and broadcasts}
\pfstep{\textbf{for each} center box, concurrently \textbf{do}}
\pfstep[1]{Split its ordinary bytes equally by index. Use the following four streams for each index.}
\pfstep[2]{$[0,H-\alpha]$\quad Gather within each box to that index.}
\pfstep[2]{$[\alpha,H]$\quad Send these sums to the same index in the center and reduce there.}
\pfstep[2]{$[H,2H-\alpha]$\quad Broadcast back along the same external links.}
\pfstep[2]{$[H+\alpha,2H]$\quad Broadcast within every box from that index.}
\pfstep[1]{In parallel, use the following streams for the reserved bytes.}
\pfstep[2]{$[0,\alpha]$\quad Send raw inputs directly to the center by index.}
\pfstep[2]{$[H-\alpha,H]$\quad Each center index adds its input and sends its sum to all other center indices.}
\pfstep[2]{$[2H-\alpha,2H]$\quad Return the complete sum to each box by index.}
\end{pfcode}

Ordinary results are available at their broadcast offsets since
$H\ge2\alpha$. The reserved inputs arrive by $2\alpha\le H-\alpha$,
and every center index knows the sum by $H+\alpha\le2H-\alpha$.
Each external direction serves its head's center group first and then
its tail's. Local rates never exceed $Bp$. Completion at
$2H+\alpha=W+(3-2/s)\alpha$ attains the lower bound.

\end{appendices}

\end{document}